\pdfoutput=1
\documentclass[letterpaper,journal]{IEEEtran}

\usepackage{graphicx}
\usepackage{tikz}
\usetikzlibrary{arrows.meta,positioning,calc}

\usepackage{amsmath,amssymb,amsfonts}
\usepackage{textcomp}
\usepackage{xcolor}
\usepackage{cite}
\usepackage{algorithm}
\usepackage{algorithmic}
\usepackage[hidelinks]{hyperref}
\usepackage{amsthm}
\hypersetup{
  pdftitle={A Prior-Weighted Pair-Distance Tail Framework for Certified Pre-Deployment Network Topology Screening},
  pdfauthor={Xinke Jian, Zhiyuan Ren, Tao Zhang, and Wenchi Cheng},
  pdfkeywords={network topology, spectral graph theory, shortest-path distance, network sampling, service-aware network design}
}

\newtheorem{theorem}{Theorem}[section]
\newtheorem{proposition}[theorem]{Proposition}
\newtheorem{lemma}[theorem]{Lemma}
\newtheorem{corollary}[theorem]{Corollary}
\newtheorem{definition}[theorem]{Definition}

\begin{document}

\title{A Prior-Weighted Pair-Distance Tail Framework for Certified Pre-Deployment Network Topology Screening}

\author{
Xinke Jian,~\IEEEmembership{Student Member,~IEEE},
Zhiyuan Ren,~\IEEEmembership{Senior Member,~IEEE},
Tao Zhang,~\IEEEmembership{Senior Member,~IEEE},
and~Wenchi Cheng,~\IEEEmembership{Senior Member,~IEEE}%

\thanks{This work has been submitted to the IEEE for possible publication. Copyright may be transferred without notice, after which this version may no longer be accessible.}%
\thanks{This work was supported by the National Key Research and
Development Program of China (No. 2024YFE0200302).}%
\thanks{Xinke Jian, Zhiyuan Ren, Tao Zhang and Wenchi Cheng are with the
State Key Laboratory of Integrated Services Networks, Xidian University,
Xi'an, China (e-mail: xkjian@stu.xidian.edu.cn; zyren@xidian.edu.cn;
zhangtao02@xidian.edu.cn;
wccheng@xidian.edu.cn).}%
\thanks{Corresponding author: Zhiyuan Ren (zyren@xidian.edu.cn)}%
}

\maketitle

\begin{abstract}
Network planning needs topology screening before traffic, routing, and queueing
details are fixed.  We identify the prior-weighted pair-distance tail
$\tau^{(\pi)}$ as the minimal sufficient representation for monotone aggregate
distance-response queries: two topology--prior instances answer the entire
query class identically if and only if their tails agree.  An explicit
normalized-Laplacian-cospectral counterexample shows the operational consequence
of spectral indeterminacy: identical full spectra permit tail crossing and
opposite strict response rankings under different profiles.  This boundary
leads to an information--guarantee map with two
branches.  Sampled distances provide profile-uniform distribution-free
guarantees, while deterministic compression yields topology-specific
finite-radius and scalar $(n,\beta,\lambda_2)$ certificates.  On the common set
of 53,154 active-regime configurations, the finite-radius certificate is
informative in 98.79\% of cases, compared with 18.04\% for the scalar closed
form.  Across 204 top-ranked positive-sensitivity candidate evaluations over
sequential edit states, 142 do not improve the recomputed mean certificate.
The framework provides rigorous structural-response screening and, when the
response profile is independently calibrated as a service upper envelope, a
one-sided operational rejection rule.
\end{abstract}

\begin{IEEEkeywords}
network topology, spectral graph theory, shortest-path distance, network
sampling, service-aware network design.
\end{IEEEkeywords}

\section{Introduction}
\label{sec:introduction}

Network topology is the first service-relevant object available in backbone
expansion, restoration, and topology reconfiguration.  At this stage, a
planner faces an information gap.  Full-stack simulation can consume detailed
capacity, traffic, routing, and queueing inputs that are not yet fixed, whereas
scalar graph summaries such as algebraic connectivity compress away the path
geometry through which endpoint pairs interact.  We ask which topology
representation preserves exactly the information needed for service-aware
screening and how guarantees degrade as that representation is compressed.

This paper addresses that question for a broad class of monotone
distance-response queries.  A query declares an endpoint-pair population
$\Omega$, a prior $\boldsymbol\pi$ describing pair importance, and a common
monotone response profile $w$.  Pair $k$ at hop distance $h_k$ receives the
declared response $w(h_k)$.  We study its prior-weighted mean $A_\pi$ and its
prior-relative response-share distortion $I_\pi$, a normalized Theil--T
functional; the raw divergence $T_\pi$ is retained alongside the normalized
quantity.  Together, $A_\pi$ and $I_\pi$ separate response level from response
concentration.  Two candidate topologies can have similar mean response while
one concentrates that response on a small subset of high-prior endpoint pairs;
$I_\pi$ exposes this distinction and prevents the mean alone from declaring the
two candidates equivalent.

The canonical interface is the prior-weighted pair-distance tail:
\begin{equation}
\tau_r^{(\pi)}=\Pr_{k\sim\pi}\{h_k>r\}.
\end{equation}
It connects network geometry to every query in the declared class:
\[
\boxed{
\begin{gathered}
\text{network topology + endpoint prior}
\Longrightarrow \tau^{(\pi)}\\[-1pt]
\tau^{(\pi)}\Longrightarrow
\substack{\text{aggregate response level}\\
\text{response-share distortion}}
\end{gathered}}
\]
The exact transfer theorem recovers both response moments from this tail.  The
distributional-completeness theorem proves the converse: two topologies agree on every
admissible monotone aggregate query if and only if their prior-weighted
distance tails agree.  Because steep monotone profiles recover every distance
threshold, no representation coarser than $\tau^{(\pi)}$ can answer the entire
query family exactly.

We connect this representation result to an end-to-end theory organized as
\emph{identification $\rightarrow$ impossibility $\rightarrow$
certification}.  Distributional completeness identifies the required
information object; response rank reversal under cospectrality locates the
limit of compressed spectral representations; and the guarantee map turns
that limit into constructive exact, probabilistic, and deterministic
procedures.

Graph spectra are known not to determine all metric structure.  We establish
the consequence required for response screening: two connected graphs with
identical full normalized-Laplacian spectra and identical
$(n,\beta,\lambda_2)$ have crossing distance tails, so two Logistic profiles
rank them in opposite orders.  Complete eigenvalue information therefore
cannot point-identify the response query.  Its constructive role is to
constrain compatible tails and certify their worst case.

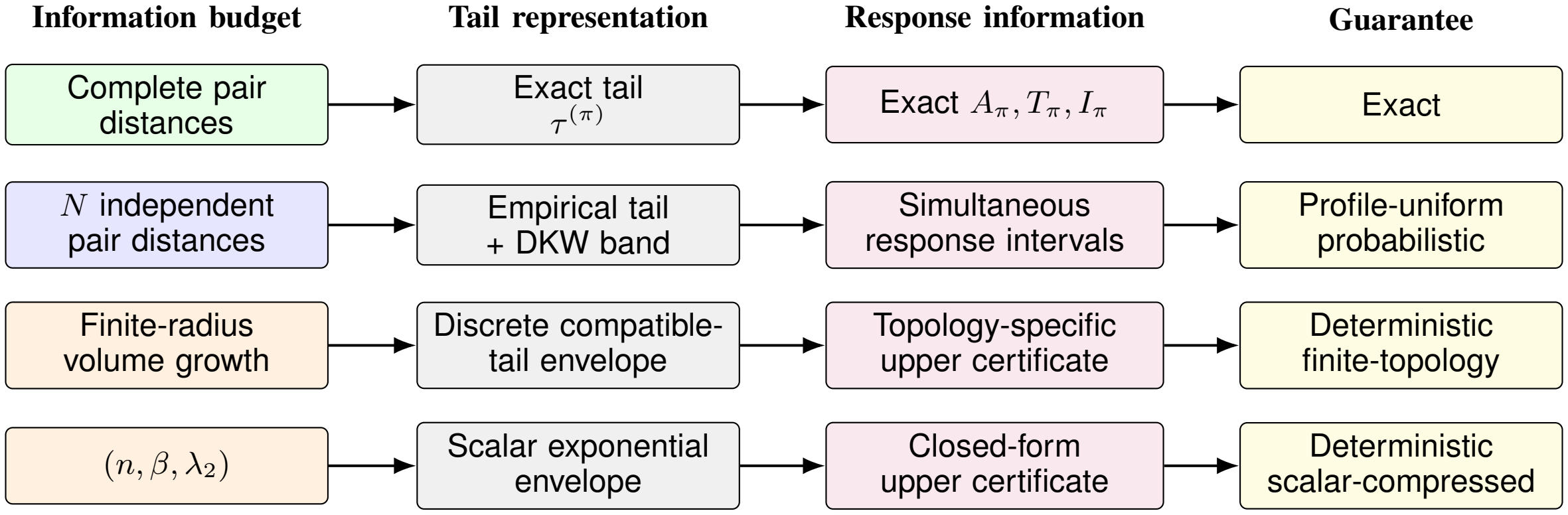
\begin{figure*}[!t]
\centering
\begin{tikzpicture}[
  font=\sffamily\small,
  >=Latex,
  box/.style={draw,rounded corners=2pt,minimum height=0.76cm,
              text width=3.0cm,align=center,inner sep=3pt},
  exact/.style={box,fill=green!10},
  sample/.style={box,fill=blue!10},
  spectral/.style={box,fill=orange!12},
  interface/.style={box,fill=gray!12},
  output/.style={box,fill=purple!9,text width=3.15cm},
  guarantee/.style={box,fill=yellow!13,text width=3.0cm},
  flow/.style={->,line width=0.75pt}]

  \node[font=\bfseries\small] at (0,2.65) {Information budget};
  \node[font=\bfseries\small] at (4.1,2.65) {Tail representation};
  \node[font=\bfseries\small] at (8.25,2.65) {Response information};
  \node[font=\bfseries\small] at (12.3,2.65) {Guarantee};

  \node[exact] (full) at (0,1.8) {Complete pair distances};
  \node[sample] (samples) at (0,0.6) {$N$ independent pair distances};
  \node[spectral] (finite) at (0,-0.6)
       {Finite-radius volume growth};
  \node[spectral] (scalar) at (0,-1.8) {$(n,\beta,\lambda_2)$};

  \node[interface] (exacttail) at (4.1,1.8)
       {Exact tail\\$\tau^{(\pi)}$};
  \node[interface] (sampletail) at (4.1,0.6)
       {Empirical tail\\+ DKW band};
  \node[interface] (finetail) at (4.1,-0.6)
       {Discrete compatible-tail envelope};
  \node[interface] (scalartail) at (4.1,-1.8)
       {Scalar exponential envelope};

  \node[output] (exactout) at (8.25,1.8) {Exact $A_\pi,T_\pi,I_\pi$};
  \node[output] (sampleout) at (8.25,0.6)
       {Simultaneous response intervals};
  \node[output] (finiteout) at (8.25,-0.6)
       {Topology-specific upper certificate};
  \node[output] (scalarout) at (8.25,-1.8)
       {Closed-form upper certificate};

  \node[guarantee] (exactg) at (12.3,1.8) {Exact};
  \node[guarantee] (sampleg) at (12.3,0.6)
       {Profile-uniform probabilistic};
  \node[guarantee] (finiteg) at (12.3,-0.6)
       {Deterministic finite-topology};
  \node[guarantee] (scalarg) at (12.3,-1.8)
       {Deterministic scalar-compressed};

  \foreach \a/\b/\c in {full/exacttail/exactout,
                           samples/sampletail/sampleout,
                           finite/finetail/finiteout,
                           scalar/scalartail/scalarout}{
    \draw[flow] (\a) -- (\b);
    \draw[flow] (\b) -- (\c);
  }
  \draw[flow] (exactout) -- (exactg);
  \draw[flow] (sampleout) -- (sampleg);
  \draw[flow] (finiteout) -- (finiteg);
  \draw[flow] (scalarout) -- (scalarg);
\end{tikzpicture}
\caption{The information--guarantee map.  Every route acts on the same
minimal sufficient distance-tail representation.  Pair sampling forms a parallel
probabilistic branch, while finite-radius geometry and scalar spectral inputs
form a deterministic compression branch.}
\label{fig:distance_tail_framework}
\end{figure*}

The resulting information--guarantee map is shown in
Fig.~\ref{fig:distance_tail_framework}.  Complete distances retain the exact
tail.  Independent pair samples retain an empirical tail whose single DKW
event supports profiles selected after sampling.  Finite-radius volume growth
retains topology-specific geometry while bounding the unseen tail.  The scalar
tuple $(n,\beta,\lambda_2)$ compresses the graph most aggressively and yields
the most portable and most conservative deterministic certificate.  Sampling
is an observation-limited probabilistic branch; finite-radius and scalar forms
constitute a deterministic compression branch.  The four routes therefore
share one minimal sufficient object without implying a total information order
between the two branches.

The map exposes two quantitative consequences.  First, on the common set of
53,154 active-regime configurations, retaining topology-specific radius and
finite-range information produces an informative certificate in 98.79\% of
cases, compared with 18.04\% for the scalar closed form.  This contrast measures
the combined cost of scalar topology compression and closed-form analytical
relaxation.  Second, local spectral sensitivity does not certify a finite edit:
among 204 top-ranked positive-sensitivity candidate evaluations over sequential
edit states, 142 do not improve the recomputed mean certificate.  Together,
these results quantify the guarantee retained by richer topology information.

The contributions form four logical layers:

\begin{enumerate}
    \item \textbf{A minimal sufficient response representation.}
    We derive exact tail-transfer identities for the aggregate response and
    prior-relative Theil--T distortion, and prove that the prior-weighted
    distance tail is sufficient and query-necessary for the full admissible
    monotone response class.

    \item \textbf{Sample once, query later.}
    One empirical pair-distance tail yields a distribution-free event that is
    simultaneous over the response class.  Profiles may be selected after
    sampling without a profile-wise union bound; a complementary fixed-profile
    route preserves tighter two-moment information.

    \item \textbf{Spectral indeterminacy becomes certification.}
    An explicit cospectral counterexample turns known spectral ambiguity into
    response rank reversal under admissible profiles.  We replace
    point-prediction from graph spectra with finite-radius and scalar
    deterministic certificates derived from expansion.

    \item \textbf{A measured information--guarantee frontier.}
    Experiments on 748 graphs quantify how radius information, discrete tail
    structure, and the signed response moment affect certificate utility.  On
    the common active subset, the 98.79\%--18.04\% informativeness gap
    measures the combined cost of scalar compression and analytical relaxation.
    The 142/204 candidate-evaluation result shows when positive local spectral
    sensitivity requires explicit post-edit recertification.
\end{enumerate}

The topology-conditioned response is the primary formal object.  A versioned,
independently calibrated upper-envelope profile promotes its aggregate readout
to a one-sided operational ceiling and enables safe early rejection.  We state
this calibration contract once in Section~\ref{sec:engineering_implications},
where it becomes an explicit input to the screening pipeline.

Section \ref{sec:related_work} positions this work relative to service-aware
optimization and spectral topology analysis; Section \ref{sec:framework}
defines the distance-tail interface and response readouts;
Section \ref{sec:main_results} develops the information--guarantee map;
Section \ref{sec:engineering_implications} turns that map into a certified
screening pipeline; Section \ref{sec:experiments} measures information loss,
sampling tightness, and finite-edit recertification; and
Section \ref{sec:conclusion} concludes the paper.

\section{Related Work}
\label{sec:related_work}

\subsection{Network Structure, Distance, and Concentration}
Network science seeks common principles linking network structure to
network function \cite{newman2003structure}.  Small-world and scale-free
models show why that link cannot be reduced to graph order or edge
density: clustering, characteristic distance, and degree heterogeneity can
change independently \cite{watts1998smallworld,barabasi1999scaling,
clauset2009powerlaw}.  We instantiate this structure--function relation through
an explicitly declared distance-response profile and identify the topology
information required to answer the resulting query class.

The spectral components utilized in this analysis are classical.  Nontrivial
Laplacian eigenvalues control expansion \cite{alon1986expanders,
hoory2006expanders}, diameter \cite{chung1989diameters,
chung1994diameter}, and mean distance \cite{mohar1991distance}.
Conductance connects the same geometry to random-walk mixing
\cite{jerrum1988conductance,boyd2004fastest}.  Higher-order Cheeger
inequalities expose multiple sparse communities through
$\lambda_k$ rather than a single global bottleneck
\cite{lee2014higherorder}; curvature-based approaches provide a distinct
route from local transport contraction to spectral-gap and concentration
inequalities \cite{ollivier2009ricci}.  These theories bound geometric or
stochastic properties of a graph.  Our transfer composes these geometric
guarantees with an endpoint prior and response profile to obtain a
prior-relative response certificate.

Algebraic connectivity is also optimized directly as a topology-design
objective, including local and global maximizer graphs under fixed vertex and
edge budgets \cite{shahbaz2023algebraic}.  That objective remains valuable for
candidate generation.  Our identification question asks which topology
representation answers an entire response-query family.  The cospectral
boundary shows that $\lambda_2$, and even the full normalized-Laplacian
spectrum, cannot answer that question by point identification.

Graph spectra are known not to determine every graph or metric property
\cite{vandam2003which}; normalized-Laplacian cospectral constructions likewise
share multiple combinatorial realizations \cite{butler2015twins}.  Our result
isolates the response-screening consequence: an explicit cospectral pair has
equal $(n,\beta,\lambda_2)$, crossing pair-distance tails, and opposite strict
rankings under two admissible profiles.  This rank reversal defines the
transition from spectral point identification to worst-case certification.

Community bottlenecks, long-diameter graphs, and degree heterogeneity determine
the conservatism of a scalar $\lambda_2$ certificate.  Our information--guarantee
map exposes that cost by placing the scalar bound beside a finite-radius form
and the exact tail.  When a full distance census is too expensive, the
Dvoretzky--Kiefer--Wolfowitz--Massart inequality gives a
distribution-free uniform deviation bound for an empirical distance
distribution \cite{massart1990tight}.  The finite-sample theorem established
in this paper composes that statistical guarantee with the response-mixture
and relative-entropy transfer to obtain a reusable service-aware certificate.
Large-graph neighborhood-function sketches also estimate distance
distributions at scale \cite{palmer2002anf,boldi2011hyperanf}.  They address
how to approximate the distribution; our sampling result addresses what one
distance-tail confidence event certifies simultaneously for profiles selected
after sampling.

\subsection{Distance-Weighted Network Functionals}
Several network descriptors assign a value to node pairs.  Global
efficiency aggregates reciprocal shortest-path distance
\cite{latora2001efficiency}, effective resistance aggregates
all-path electrical connectivity \cite{ellens2011resistance}, and
communicability weights walks through matrix functions
\cite{estrada2008communicability}.  Graph diffusion and regularization
kernels similarly construct topology-dependent pair similarities from
the graph Laplacian \cite{smola2003kernels}.  These methods reveal
structural accessibility, redundancy, or similarity, but their weighting
rule is intrinsic to the descriptor.

Our distance-response profile is an externally declared query: changing it
changes the service question while keeping the graph fixed.  The resulting
pair responses are normalized against a declared endpoint prior to obtain an
aggregate response level and a
prior-relative response-share distortion. An operational upper-envelope
contract, when available, is a separate semantic layer. This separation between
network geometry, endpoint importance, and the response kernel provides the
structure for the subsequent transfer theorem.

\subsection{Demand-Aware Design and Operational Bounds}
Demand-aware network design represents communication as a probability
distribution over endpoint pairs.  Bounded-degree designs minimize
expected path length under that distribution and admit entropy-based
lower bounds \cite{avin2017demand}; self-adjusting formulations further
distinguish demand-oblivious, fixed demand-aware, and dynamically
reconfigurable networks \cite{avin2018demandaware}.  Recent work jointly
optimizes topology and routing for congestion or throughput in
reconfigurable networks \cite{dai2024congestion,griner2026topology}.
These methods search for a topology, routing, or reconfiguration schedule
under an explicit traffic and capacity model.  Our framework evaluates each
candidate topology against an auditable endpoint distribution and therefore
provides a certified screening stage for such design pipelines.

Operational performance-bound frameworks consume the candidates that survive
topology screening.  Deterministic network calculus derives backlog and delay bounds
from arrival constraints, service curves, and paths through network
elements \cite{cruz1991calculus1,cruz1991calculus2,
leboudec2001networkcalculus}.  These tools use arrival constraints, service
curves, and paths to decide realized operation.  Our calibrated mean ceiling
acts earlier: it rejects a candidate whose topology-conditioned upper envelope
already misses the aggregate target, reserving detailed analysis for the
survivors.

\subsection{Graph Entropy and the Missing Transfer Principle}
Graph entropy has been defined from partitions, structural
information functionals, network ensembles, and Laplacian spectra
\cite{dehmer2011history,anand2009entropy,dedomenico2016spectral}.
Distance-based graph entropies further demonstrate that metric
information can induce meaningful graph probability distributions
\cite{ilic2015distanceentropy}; recent random-walk entropy similarly
targets the structural complexity of directed networks
\cite{zhang2024rwe}.  These descriptors quantify the complexity of a
topology, an ensemble, or a spectral representation.
Shortest-path information also underlies path-based distribution measures
and Network Portrait Divergence for comparing graphs
\cite{wang2020path,bagrow2019portrait}.  Those methods compare
graph-derived path-length or portrait distributions across networks,
whereas the probability distribution considered in this work is the
endpoint-prior response share used to certify a fixed topology under a
declared response profile.

Complete graph-distance distributions are themselves classical objects. The
Wiener polynomial stores the number of unordered vertex pairs at every
distance, and has been used to derive distance and timing statistics for
families of computer-network graphs \cite{elenbogen2007distance}. Once that
histogram is available, evaluating $\mathbb E[f(H)]$ for any fixed discrete
kernel $f$ is immediate.  Our contribution is the joint representation and
guarantee boundary: necessity for the entire declared query family, strict
response rank reversal under identical normalized-Laplacian spectra, and the
guarantees recoverable from sampled observations and deterministic compression.

The probability object analyzed here is the response share created when a
declared endpoint prior is filtered by topology-dependent pair distances and an
external monotone response profile. Its Kullback--Leibler divergence is relative
to the declared demand prior, rather than to a graph ensemble or a Laplacian
density matrix. It is therefore interpreted as a fixed-query response-share
distortion, not as a universal fairness or topology-quality score.

This work establishes a transfer chain from a prior-weighted pair-distance
tail to topology-conditioned global response, then to finite-sample and
spectral guarantees.  Distributional completeness identifies the minimal
sufficient object; spectral non-recoverability marks its compressed boundary; and the
information--guarantee map specifies what exact distances, sampled distances,
finite-radius geometry, and spectral scalars can each support.

\subsection{Prior-Relative Distortion Functionals}
Theil--T classically compares resource shares with population shares and is
equivalently a relative entropy
\cite{theil1967economics,shorrocks1980decomposable}. Here, pair response $w_k$
plays the role of the positive observation and endpoint prior $\pi_k$ supplies
the reference population.  We adopt this divergence because its two-moment
form admits an exact signed tail transfer.

This object differs from graph-centralization uses of Theil based on degree or
Laplacian distributions \cite{simmons2018theil} and from network fairness
indices applied to allocated rates or resources
\cite{jain1984fairness,lan2009axiomatic}. We use it because its response-share
form retains the endpoint prior explicitly and admits the exact two-moment
identity in \eqref{eq:direct_KL_reduction}, which enables the signed tail
transfer and subsequent certificates. Jain, Gini, coefficient-of-variation,
and R\'enyi measures encode different dispersion questions.  Theil--T supplies
the downstream distortion readout, while the distance tail supplies the
minimal sufficient topology representation for the declared query class.

\begin{table*}[!t]
\centering
\caption{Positioning against the closest analytical families}
\label{tab:related_work_positioning}
\begin{tabular}{p{0.18\textwidth}p{0.23\textwidth}p{0.22\textwidth}p{0.23\textwidth}}
\hline
Family & Required inputs & Primary output & Relation to the distance-tail framework\\
\hline
Spectral expansion and concentration
\cite{hoory2006expanders,lee2014higherorder,ollivier2009ricci}
& Graph or Markov geometry
& Expansion, mixing, clustering, or concentration bounds
& Supplies the expansion engine for compatible-tail certificates.\\
Distance and communicability functionals
\cite{latora2001efficiency,estrada2008communicability}
& Graph topology and an intrinsic pair weighting
& Accessibility or pairwise structural affinity
& Supplies intrinsic pair kernels; our kernel is query-declared.\\
Graph entropy
\cite{dehmer2011history,dedomenico2016spectral,zhang2024rwe}
& Topology, ensemble, partition, or spectrum
& Structural complexity or network comparison
& Complements the prior-relative response-share probability object.\\
Exact distance distributions and Wiener polynomials
\cite{elenbogen2007distance}
& Complete pair-distance counts or their generating polynomial
& Exact distance and timing statistics for graph families
& Supplies the complete distance-law representation characterized here.\\
Theil and fairness indices
\cite{theil1967economics,shorrocks1980decomposable,jain1984fairness,lan2009axiomatic,simmons2018theil}
& Positive observations and population weights, or allocated network resources
& Inequality, fairness, or graph centralization
& Supplies the downstream divergence used by the exact tail transfer.\\
Demand-aware topology design
\cite{avin2017demand,dai2024congestion,griner2026topology}
& Pair-demand distribution and design constraints
& A topology minimizing communication cost
& Receives certified candidate evaluations and finite-edit acceptance tests.\\
Network calculus
\cite{cruz1991calculus1,cruz1991calculus2}
& Arrival/service curves, routes, and schedulers
& Backlog and delay bounds
& Provides realized-service analysis after topology screening.\\
This work
& Topology, endpoint prior, and declared response profile; independent upper-envelope calibration required only for operational interpretation
& Exact distance-tail transfer to topology-conditioned global response; reusable finite-sample guarantees; deterministic spectral upper certificates and an explicit spectral-indeterminacy counterexample
& Establishes distributional necessity, its spectral identification boundary, and
the probabilistic and deterministic guarantees recoverable under compression.\\
\hline
\end{tabular}
\end{table*}

\section{Problem Formulation and Distance-Tail Interface}
\label{sec:framework}

This section defines the topology, endpoint prior, declared response query,
pair-distance tail, and two primary global-response readouts.  Spectral inputs
are introduced only when the compressed route is developed in
Section~\ref{sec:spectral_certification}.

\subsection{Network Topology and Pair Distances}
Let $G=(V,E)$ be a finite, simple, connected, undirected, and unweighted
graph with $|V|=n\geq3$. The set of unordered pairs of nodes is denoted by
$K=\{\{u,v\}: u,v \in V, u \ne v\}$, comprising a total of $M = n(n-1)/2$ pairs.
Logarithmic normalizations in subsequent derivations are computed with respect
to $\ln(M)$.  For a declared pair $k=\{u,v\}$, let $h_k=h(u,v)$ denote
its shortest-path hop count.

\subsection{Declared Query and Response Readouts}
The declared response query maps shortest-hop distance to a normalized pair
response. At this stage $w$ specifies only the
query applied to topology-identifiable shortest-hop distances.  Conditions
under which the same profile can serve as an operational upper envelope are
separated into Section~\ref{sec:operational_contract}.

Let $w:\mathbb{R}\to(0,1]$ represent an externally declared non-increasing response profile, and set $w_{uv} = w(h(u,v))$. For the explicit spectral specialization developed in Section~\ref{sec:main_results}, the profile is instantiated via the Logistic model:
\begin{equation}
w_{uv} = \frac{1}{1+\exp\!\big(a\,[h(u,v)-h_0]\big)},
\label{eq:service_response}
\end{equation}
where $a>0$ specifies the response steepness and $h_0>0$ represents the declared hop-distance threshold. Both parameters formally define the service query under evaluation; modifying either parameter alters the service specification rather than the underlying network infrastructure.

In the baseline model, equal prior importance is assigned to all node pairs.
The mean declared response and its normalized response share are
\begin{equation}
A=\frac{1}{M}\sum_{\{x,y\}\in K}w_{xy},
\qquad
p_{uv} = \frac{w_{uv}}{M A},
\label{eq:response_share}
\end{equation}
yielding a comparison between this response share and the uniform pair prior
$u_{uv}=1/M$. The raw prior-relative distortion and its bounded normalized form
are
\begin{equation}
T(a,h_0;G) := D_{\mathrm{KL}}(\mathbf{p}\Vert\mathbf{u}),
\qquad
I(a,h_0;G) := \frac{T(a,h_0;G)}{\ln(M)}.
\label{eq:service_imbalance}
\end{equation}
Here,
$D_{\mathrm{KL}}(\mathbf{p}\Vert\mathbf{u})
=\sum_{\{u,v\}\in K}p_{uv}\ln(p_{uv}/u_{uv})$.
Equivalently,
$I=1-H(\mathbf p)/\ln M$, yielding $0\leq I\leq1$.
$T$ evaluates to zero when the declared response leaves the uniform pair prior
unchanged and increases as the response share concentrates on a smaller subset
of pairs. Thus $T$ measures topology-induced response-share distortion for the
fixed query, while $I$ places that distortion in $[0,1]$ for the fixed uniform
prior. Neither quantity asserts that uniformity is a universal topology-quality
objective. The primary readouts are the mean response $A$ and normalized
response-share distortion $I$; $T$ is the corresponding raw divergence that
must be retained when the prior changes. Section~\ref{sec:endpoint_prior} extends this construction to
declared communicating endpoints and nonuniform demand priors without altering
the proof architecture.

\subsection{Declared Endpoints and Nonuniform Demand}
\label{sec:endpoint_prior}
The uniform all-pairs model provides a topology-centric baseline without
assuming equal traffic across all pairs. Let $\Omega\subseteq K$, with
$|\Omega|\geq2$, denote the declared set of communicating endpoint pairs,
and let $\boldsymbol{\pi}=(\pi_k)_{k\in\Omega}$ represent a demand prior
satisfying $\pi_k>0$ and $\sum_{k\in\Omega}\pi_k=1$. The aggregate
prior-weighted response and response share are defined as
\begin{equation}
A_\pi=\sum_{k\in\Omega}\pi_k w_k,\qquad
p_k^{(\pi)}=\frac{\pi_k w_k}{A_\pi},
\end{equation}
and the prior-aware index is formulated as
\begin{equation}
\begin{aligned}
T_\pi&:=D_{\mathrm{KL}}(\mathbf p^{(\pi)}\Vert\boldsymbol{\pi}),
&\pi_{\min}&:=\min_{k\in\Omega}\pi_k,\\
I_\pi&:=\frac{T_\pi}{\ln(1/\pi_{\min})}.&&
\end{aligned}
\label{eq:prior_aware_index}
\end{equation}
Let $H$ denote the distance of a random endpoint pair drawn from
$\boldsymbol\pi$.  Its prior-weighted pair-distance tail is
\begin{equation}
\tau_r^{(\pi)}:=\Pr_\pi\{H>r\}.
\label{eq:prior_weighted_tail_definition}
\end{equation}
This tail is the common representation transferred into the response readouts
in Section~\ref{sec:main_results}.

The denominator is the support-extremal supremum of the divergence over response
shares for the fixed declared prior. Under the strictly positive response model,
it remains an upper bound that need not be attained, ensuring
$0\leq I_\pi\leq1$. The uniform all-pairs definition
\eqref{eq:service_imbalance} is recovered when $\Omega=K$ and $\pi_k=1/M$.

This construction decouples structural reachability $G$ from the declared
service population $(\Omega,\boldsymbol{\pi})$.  The raw divergence $T_\pi$
measures response-share displacement from that prior, while $I_\pi$ is its
within-prior support-extremal normalization.  Because a small $\pi_{\min}$ can
dominate the normalization, evaluations report $T_\pi$ together with $I_\pi$
and compare normalized values only under a fixed prior version.  The Abilene
replay in Section~\ref{sec:experiments} demonstrates this effect; a formal
statement and proof are retained in the supplementary material.

\section{The Information--Guarantee Map}
\label{sec:main_results}

This section first identifies the minimal sufficient distance-tail representation and proves
that even the full normalized-Laplacian spectrum cannot identify it.  It then
develops two guarantee branches: pair samples provide profile-uniform
probabilistic guarantees, while finite-radius geometry and normalized-
Laplacian scalars provide successively compressed deterministic certificates.

\subsection{Exact Transfer and Query Completeness}

The primary outputs are the mean response $A_\pi$ and normalized
response-share distortion $I_\pi$, with $T_\pi$ retained as the raw divergence.
The quantities $J_\pi=1-A_\pi$ and
$\nu_\pi=\mathbb E_\pi[w\ln w]$ introduced below are auxiliary proof variables,
not additional response indices.

\begin{theorem}[Exact Prior-Aware Distance-Tail Transfer]
\label{thm:universal_transfer}
Let $w_k\in(0,1]$ represent declared response values on
$(\Omega,\boldsymbol{\pi})$, let
$A_\pi=\mathbb E_\pi[w]$, and let
$\nu_\pi=\mathbb E_\pi[w\ln w]$. Then
\begin{equation}
D_{\mathrm{KL}}(\mathbf p^{(\pi)}
\Vert\boldsymbol{\pi})
 =
\frac{\mathbb E_\pi[w\ln w]}{A_\pi}
-\ln A_\pi .
\label{eq:direct_KL_reduction}
\end{equation}
If, in addition, $w_k=w(h_k)$ for a single common response function $w$, where
$w(r)$ is absolutely continuous and non-increasing with
$\lim_{r\to-\infty}w(r)=1$ and
$\lim_{r\to\infty}w(r)=0$, let
$\phi(r)=w(r)\ln w(r)$ be defined. Both response moments are then determined
exactly by the pair-distance tail:
\begin{equation}
\begin{aligned}
J_\pi:=1-A_\pi
&=
\int_{-\infty}^{\infty}
\tau_r^{(\pi)}[-w'(r)]\,dr,\\
\nu_\pi
&=
\int_{-\infty}^{\infty}
\tau_r^{(\pi)}\phi'(r)\,dr,
\qquad
\tau_r^{(\pi)}=\mathbb P_\pi\{h>r\}.
\end{aligned}
\label{eq:general_kernel_tail_transfer}
\end{equation}
Consequently, the index is formulated as the exact distance-tail functional:
\begin{equation}
I_\pi=
\frac{\nu_\pi/(1-J_\pi)-\ln(1-J_\pi)}
{\ln(1/\pi_{\min})}.
\label{eq:exact_tail_index}
\end{equation}
\end{theorem}

\begin{proof}
The equality in \eqref{eq:direct_KL_reduction} is obtained by substituting
$p_k^{(\pi)}=\pi_kw_k/A_\pi$. Furthermore, since
$1-w(h)=\int_{-\infty}^{h}[-w'(r)]\,dr$, the first identity in
\eqref{eq:general_kernel_tail_transfer} is yielded by Tonelli's theorem. Because
$\phi(-\infty)=\phi(\infty)=0$ and
$\int|\phi'(r)|\,dr=2/e$, the second identity is established via the same
tail-integration identity applied to the signed, absolutely integrable derivative
$\phi'$. Substituting $A_\pi=1-J_\pi$ completes the proof of
\eqref{eq:exact_tail_index}.
\end{proof}

Theorem~\ref{thm:universal_transfer} establishes \emph{sufficiency}: one
prior-weighted distance tail determines every response readout used here.  The
next theorem establishes the matching query-relative \emph{necessity}: any
representation that answers the entire admissible aggregate-query class must
distinguish distinct prior-weighted distance tails.

Let $\mathcal W$ denote the class of common response profiles satisfying the
regularity and boundary conditions in
Theorem~\ref{thm:universal_transfer}. For a connected topology $G$ on the same
declared endpoint-pair population $(\Omega,\boldsymbol\pi)$, write
$H_G$ for its random pair distance,
$\tau_G^{(\pi)}(r)=\Pr_\pi\{H_G>r\}$, and
$A_\pi(G;w)=\mathbb E_\pi[w(H_G)]$.

\begin{definition}[Monotone-Response Query Equivalence]
\label{def:query_equivalence}
Two topology--prior instances are query-equivalent, written
$(G_1,\boldsymbol\pi)\equiv_{\mathcal W}
(G_2,\boldsymbol\pi)$, if
$A_\pi(G_1;w)=A_\pi(G_2;w)$ for every $w\in\mathcal W$.
A representation is query-complete when equal representations imply this
equivalence, and query-minimal when its equality classes coincide with the
$\equiv_{\mathcal W}$ classes.
\end{definition}

\begin{theorem}[Distributional Sufficiency and Necessity of the Distance Tail]
\label{thm:tail_query_completeness}
For two such topologies $G_1$ and $G_2$, the following statements are
equivalent:
\begin{align*}
&\tau_{G_1}^{(\pi)}(r)=\tau_{G_2}^{(\pi)}(r)
&&\text{for every }r\in\mathbb R;\\
&A_\pi(G_1;w)=A_\pi(G_2;w)
&&\text{for every }w\in\mathcal W;\\
&A_\pi(G_1;w_{a,t})=A_\pi(G_2;w_{a,t})
&&\text{for every }a>0,~t\in\mathbb R,
\end{align*}
where $w_{a,t}(r)=[1+\exp(a(r-t))]^{-1}$. Whenever these equivalent statements
hold, the signed moment $\nu_\pi$, raw divergence $T_\pi$, and normalized
distortion $I_\pi$ also agree for every $w\in\mathcal W$.  Hence
$\tau^{(\pi)}$ is minimal sufficient in the sense of
Definition~\ref{def:query_equivalence}: any representation that answers every
query in $\mathcal W$ exactly must distinguish any two instances with different
prior-weighted distance tails.
\end{theorem}

\begin{proof}
Tail equality implies equality of $A_\pi=1-J_\pi$ for every $w\in\mathcal W$
by \eqref{eq:general_kernel_tail_transfer}; equality over all of $\mathcal W$
implies equality over its Logistic subfamily. Conversely, fix an integer
$m\geq0$, set $t=m+1/2$, and let $a\to\infty$. Because graph distances are
integer-valued, $w_{a,t}(H_G)$ converges pointwise to
$\mathbf 1\{H_G\leq m\}$. Dominated convergence therefore recovers equality of
the two distance distribution functions at every integer, hence equality of
their tails for every real radius. The signed-moment conclusion follows from
the second identity in \eqref{eq:general_kernel_tail_transfer}; substitution into
\eqref{eq:direct_KL_reduction} gives the claims for $T_\pi$ and $I_\pi$.
\end{proof}

\paragraph*{Ordering consequence.}
The classical first-order stochastic order specialized to this query class
gives the equivalence
\begin{align}
\tau_{G_1}^{(\pi)}(r)&\leq\tau_{G_2}^{(\pi)}(r)
&&\text{for every }r\in\mathbb R,
\label{eq:tail_stochastic_order}\\
A_\pi(G_1;w)&\geq A_\pi(G_2;w)
&&\text{for every }w\in\mathcal W.
\label{eq:profile_universal_A_order}
\end{align}
If the two tails cross strictly, there exist two finite-parameter Logistic
profiles that induce opposite strict orderings of their aggregate responses.
Equation~\eqref{eq:tail_stochastic_order} and the nonnegative kernel $-w'$
imply \eqref{eq:profile_universal_A_order} through
\eqref{eq:general_kernel_tail_transfer}. The converse follows by the same steep
Logistic approximation used in Theorem~\ref{thm:tail_query_completeness}. At
each strict tail inequality, convergence to the corresponding threshold query
preserves that strict sign for all sufficiently large finite $a$.
This order \cite{shaked2007stochastic} applies to the
aggregate level $A_\pi$; neither pointwise tail order nor pointwise response
order generally preserves the normalized response-share divergence
$T_\pi$ or $I_\pi$.

Distribution separation, stochastic ordering, and the weighted Theil--T
identity are classical ingredients.  Their role here is to establish one
representation theorem: $\tau^{(\pi)}$ is the exact quotient for the declared
query class, and it recovers both response moments when positive observations
are generated by a common monotone graph-distance response.  Query minimality
is relative to this class; it does not assert completeness for graph
isomorphism or operational network state.

For later upper certificates, the exact signed moment may be relaxed through
the supporting inequality
\begin{equation}
I_\pi\leq
\frac{-\ln(1-J_\pi)}{\ln(1/\pi_{\min})}.
\label{eq:universal_transfer_bound}
\end{equation}
Since $w\ln w\leq0$ on $[0,1]$, the exact second-moment contribution
$\nu_\pi/A_\pi$ in \eqref{eq:direct_KL_reduction} is nonpositive and may be
omitted.  Equation~\eqref{eq:universal_transfer_bound} is a reusable
one-moment relaxation, not the exact transfer itself.

The exact transfer omits no response moment; the signed $w\ln w$ term is relaxed
only when the simplified upper envelope in
\eqref{eq:universal_transfer_bound} is required.  Neither result depends on
$\lambda_2$ or a bounded degree ratio.  Connectivity keeps declared hop
distances finite, and the exact transfer remains independent of the Logistic
specialization used later for closed-form spectral certificates.

\subsection{Full-Spectrum Identification Boundary}
\label{sec:spectral_certification}
Let $W$ be the adjacency matrix, $D$ the diagonal degree matrix, and
\begin{equation}
\mathcal L=I-D^{-1/2}WD^{-1/2}
\end{equation}
the normalized Laplacian \cite{chung1997spectral}.  Its second-smallest
eigenvalue $\lambda_2$ is the normalized spectral gap.  Let $\Delta$ and
$\delta$ be the maximum and minimum degrees and set
$\beta=\Delta/\delta$.

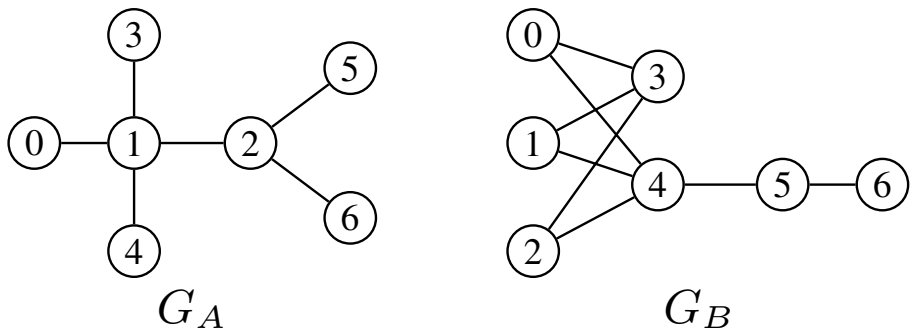
\begin{figure}[!t]
\centering
\begin{tikzpicture}[
  x=0.55cm,y=0.55cm,
  vertex/.style={circle,draw,inner sep=0pt,minimum size=3.4mm,font=\scriptsize},
  every path/.style={line width=0.45pt}]
  \node[vertex] (a0) at (-2.0,0) {0};
  \node[vertex] (a1) at (-0.8,0) {1};
  \node[vertex] (a2) at (0.6,0) {2};
  \node[vertex] (a3) at (-0.8,1.3) {3};
  \node[vertex] (a4) at (-0.8,-1.3) {4};
  \node[vertex] (a5) at (1.8,0.9) {5};
  \node[vertex] (a6) at (1.8,-0.9) {6};
  \draw (a0)--(a1)--(a2);
  \draw (a1)--(a3) (a1)--(a4) (a2)--(a5) (a2)--(a6);
  \node[font=\small] at (-0.1,-2.0) {$G_A$};

  \node[vertex] (b0) at (4.0,1.3) {0};
  \node[vertex] (b1) at (4.0,0) {1};
  \node[vertex] (b2) at (4.0,-1.3) {2};
  \node[vertex] (b3) at (5.5,0.8) {3};
  \node[vertex] (b4) at (5.5,-0.5) {4};
  \node[vertex] (b5) at (7.0,-0.5) {5};
  \node[vertex] (b6) at (8.2,-0.5) {6};
  \draw (b0)--(b3) (b0)--(b4)
        (b1)--(b3) (b1)--(b4)
        (b2)--(b3) (b2)--(b4)
        (b4)--(b5)--(b6);
  \node[font=\small] at (6.0,-2.0) {$G_B$};
\end{tikzpicture}
\caption{Normalized-Laplacian-cospectral graphs with different uniform
pair-distance tails. Their common spectrum and distance histograms are given in
Proposition~\ref{prop:spectral_nonidentifiability}.}
\label{fig:cospectral_distance_counterexample}
\end{figure}

\begin{proposition}[Spectral Indeterminacy and Response Rank Reversal]
\label{prop:spectral_nonidentifiability}
For the two connected graphs in
Fig.~\ref{fig:cospectral_distance_counterexample}, $n=7$, $\beta=4$, and the
normalized-Laplacian spectrum is identical:
\begin{equation}
\left\{0,1-\frac{1}{\sqrt2},1,1,1,
1+\frac{1}{\sqrt2},2\right\}.
\label{eq:cospectral_common_spectrum}
\end{equation}
Under the uniform prior on the 21 unordered vertex pairs, however, their
distance-count vectors are
\begin{equation}
\begin{aligned}
(N_1,N_2,N_3,N_4)(G_A)&=(6,9,6,0),\\
(N_1,N_2,N_3,N_4)(G_B)&=(8,8,4,1).
\end{aligned}
\label{eq:cospectral_distance_histograms}
\end{equation}
Consequently, neither the full normalized-Laplacian spectrum nor the scalar
tuple $(n,\beta,\lambda_2)$ identifies the prior-weighted distance tail or its
query-equivalence class. Moreover,
$\tau_{G_A}(1)=15/21>13/21=\tau_{G_B}(1)$ while
$\tau_{G_A}(3)=0<1/21=\tau_{G_B}(3)$, so the two graphs admit opposite strict
aggregate-response rankings under two Logistic profiles.
\end{proposition}

\begin{proof}
The exact characteristic-polynomial and distance-count calculation is given in
the supplementary material. The non-identifiability conclusion follows from
Theorem~\ref{thm:tail_query_completeness}; the order reversal follows from the
strict tail crossing and steep-Logistic ordering argument above.
\end{proof}

Proposition~\ref{prop:spectral_nonidentifiability} grounds the need for the
guarantee map: because normalized-Laplacian eigenvalues do not select one
distance-law equivalence class, they cannot point-predict responses across the
query family.  Sampled observation and deterministic certification are two
constructive guarantee branches for this indeterminacy.

\subsection{Sampled Tail: Reuse and Fixed-Profile Tightness}

\noindent\textbf{One sampled distance set supports the entire admissible
profile class.}  The central sampling object is the empirical distance tail, not a
profile-specific response average.  Consequently, a profile may be selected
after the tail has been sampled without a profile-wise union bound.

In this subsection the additional subscript $w$ makes the profile quantifier
explicit: $A_{\pi,w}=\mathbb E_\pi[w(H)]$,
$J_{\pi,w}=1-A_{\pi,w}$, and
$\nu_{\pi,w}=\mathbb E_\pi[w(H)\ln w(H)]$.

\begin{theorem}[Profile-Uniform Finite-Sample Certificate]
\label{thm:sampled_certificate}
Let $N\in\mathbb N$ and $0<\alpha<1$.
Draw endpoint pairs independently from $\boldsymbol{\pi}$ and let their
distances be $H_1,\ldots,H_N$. For every $w\in\mathcal W$, define
\begin{equation}
\begin{aligned}
\widehat A_{N,w}&=\frac{1}{N}\sum_{\ell=1}^{N}w(H_\ell),
&\widehat J_{N,w}&=1-\widehat A_{N,w},\\
\widehat\nu_{N,w}&=\frac{1}{N}\sum_{\ell=1}^{N}
w(H_\ell)\ln w(H_\ell),
&\epsilon_{N,\alpha}
&=\sqrt{\frac{\ln(2/\alpha)}{2N}} .
\end{aligned}
\label{eq:sampled_quantities}
\end{equation}
Then, with probability at least $1-\alpha$, the following inequalities hold
simultaneously for every $w\in\mathcal W$:
\begin{equation}
\left|A_{\pi,w}-\widehat A_{N,w}\right|
\leq\epsilon_{N,\alpha},
\qquad
\left|\nu_{\pi,w}-\widehat\nu_{N,w}\right|
\leq\frac{2}{e}\epsilon_{N,\alpha}.
\label{eq:sampled_profile_uniform_moments}
\end{equation}
On the same event, for every $w\in\mathcal W$,
\begin{equation}
J_{\pi,w}\leq
B_{N,\alpha}(w):=
\min\{1,\widehat J_{N,w}+\epsilon_{N,\alpha}\}.
\label{eq:sampled_J_bound}
\end{equation}
Whenever $B_{N,\alpha}(w)<1$, it also certifies
\begin{equation}
I_{\pi,w}\leq
U_{N,\alpha}(w):=
\frac{-\ln(1-B_{N,\alpha}(w))}
{\ln(1/\pi_{\min})}.
\label{eq:sampled_I_certificate}
\end{equation}
If the calibrated-envelope contract holds for a selected $w$, then
\begin{equation}
\min\{1,\widehat A_{N,w}+\epsilon_{N,\alpha}\}
<S_{\mathrm{tar}}
\label{eq:sampled_operational_rejection}
\end{equation}
rules out the aggregate target with the same confidence.
\end{theorem}

The proof applies the Dvoretzky--Kiefer--Wolfowitz--Massart inequality to the
empirical distance tail and integrates the uniform tail deviation against
$-w'$ and the signed derivative of $w\ln w$. Their total variations are $1$
and $2/e$, respectively. Crucially, the DKW event contains no response-profile
parameter; hence the quantifier over the uncountable class $\mathcal W$ requires
no union bound. Substitution into the one-moment relaxation gives
\eqref{eq:sampled_I_certificate}. Full details are provided in the
supplementary material.
The probability in Theorem~\ref{thm:sampled_certificate} is defined strictly over
the endpoint-pair sampling process, with the network topology and prior held
fixed. A profile or profile version may be selected after observing the sampled
tail without invalidating the simultaneous statement. The absolute concentration
radii for $A_{\pi,w}$ and $\nu_{\pi,w}$ are independent of $n$, $|\Omega|$,
and the cardinality of the profile class. This does not provide a nonvacuous
uniform error bound for $I_{\pi,w}$ without a uniform positive lower bound on
$A_{\pi,w}$: if the lower endpoint
$\max\{0,\widehat A_{N,w}-\epsilon_{N,\alpha}\}$ is zero, the valid normalized
interval is $[0,1]$.  Thus profile-uniform reuse is informative when the
response mass dominates the sampling radius; extreme-tail queries require a
larger $N$ or the fixed-profile two-moment route below. For instance, setting
$N=10^4$ and $\alpha=0.01$ yields
$\epsilon_{N,\alpha}=0.0163$. Shortest-path computation is thereby transformed
from an exhaustive all-pairs distance census into sampled queries that can be
grouped by source vertex or queried from a precomputed distance oracle.

For an unweighted graph with $m_E=|E|$, an exhaustive distance census executed
via breadth-first search from every vertex requires $O(n(n+m_E))$ time. Computing
the topology-specific activation radius $r_*$ incurs the same worst-case
complexity, though individual source searches may terminate once the associated
ball encompasses over half the graph volume; this yields a tighter certificate
rather than a guaranteed computational reduction. When $N$ sampled pairs span
$n_{\mathrm{src}}$ distinct source vertices, grouped breadth-first searches
require $O(n_{\mathrm{src}}(n+m_E)+N)$ time, where
$n_{\mathrm{src}}\leq\min\{N,n\}$. For sparse iterative computation of $\lambda_2$,
the dominant matrix--vector operations scale as $O(Tm_E)$ over $T$ iterations,
where $T$ and associated overheads are dictated by solver tolerance and spectral
gap separation.

The map orders information only within each branch, not between observation
and deterministic-compression routes.  The finite-radius route is not claimed
as an asymptotic runtime improvement over all-source breadth-first search.  It
isolates the geometric information---local metric balls to half volume plus a
diameter bound---that restores an informative deterministic certificate without
retaining a complete pair-distance histogram.  Early termination is an
instance-dependent benefit; searches that span essentially the whole graph
naturally produce the exact tail.  Pair sampling serves the separate
observation-limited regime in which a bounded number of source queries or
distance-oracle calls is available.

\begin{table*}[!t]
\centering
\caption{The information--guarantee frontier}
\label{tab:evaluation_hierarchy}
\begin{tabular}{p{0.18\textwidth}p{0.24\textwidth}p{0.24\textwidth}p{0.247\textwidth}}
\hline
Route & Required information & Computational statement & Proper role\\
\hline
Exact route
& Complete pair-level distances or a prior-weighted distance histogram
& $O(n(n+m_E))$ by all-source BFS in an unweighted graph
& Exact $A_\pi$, $T_\pi$, and $I_\pi$ for the declared prior and every kernel supported by the retained representation.\\
Sampled route
& Independent endpoint-pair draws and sampled distances
& $O(n_{\mathrm{src}}(n+m_E)+N)$ without an oracle
& Parallel observation-limited route with a distribution-free, profile-uniform probabilistic certificate.\\
Finite-radius route
& Per-source volume growth to $r_*$, a valid diameter upper bound, and spectral tail
& Same worst-case order as all-pairs BFS, with possible early stopping
& Information benchmark for the guarantee recoverable from local volume growth and a diameter constraint.\\
Scalar spectral route
& $(n,\beta,\lambda_2)$
& Sparse eigensolve plus scalar evaluation
& Closed-form deterministic certificate under the strongest topology compression.\\
\hline
\end{tabular}
\end{table*}

\begin{corollary}[Fixed-Profile Moment-Tightened Sample Certificate]
\label{cor:sampled_moment_certificate}
Under the sampling conditions of
Theorem~\ref{thm:sampled_certificate}, let
\begin{equation}
\widehat\nu_N=
\frac{1}{N}\sum_{\ell=1}^{N}w(H_\ell)\ln w(H_\ell),
\qquad
\rho_{N,\alpha}=
\sqrt{\frac{\ln(4/\alpha)}{2N}},
\label{eq:sampled_moment_quantities}
\end{equation}
and define
\begin{equation}
\begin{aligned}
\mu_L&=\max\{0,\widehat A_N-\rho_{N,\alpha}\},\\
\mu_U&=\min\{1,\widehat A_N+\rho_{N,\alpha}\},\\
\nu_L&=\max\{-1/e,\widehat\nu_N-\rho_{N,\alpha}/e\},\\
\nu_U&=\min\{0,\widehat\nu_N+\rho_{N,\alpha}/e\}.
\end{aligned}
\label{eq:sampled_moment_intervals}
\end{equation}
For $\mu>0$, write
$f_\nu(\mu)=\nu/\mu-\ln\mu$ and define
\[
\mathcal C_U=
\{\mu_L,\mu_U\}
\cup\big(\{-\nu_U\}\cap[\mu_L,\mu_U]\big).
\]
If $\mu_L>0$, then, with probability at least $1-\alpha$,
\begin{equation}
\begin{aligned}
L^{\mathrm{mom}}_{N,\alpha}
&:=
\frac{\max\{0,\min_{\mu\in\{\mu_L,\mu_U\}}
f_{\nu_L}(\mu)\}}
{\ln(1/\pi_{\min})}
\leq I_\pi,\\
I_\pi
&\leq
U^{\mathrm{mom}}_{N,\alpha}:=
\min\left\{1,\,
\frac{\max_{\mu\in\mathcal C_U}f_{\nu_U}(\mu)}
{\ln(1/\pi_{\min})}\right\}.
\end{aligned}
\label{eq:sampled_moment_certificate}
\end{equation}
If $\mu_L=0$, the interval returns the valid but vacuous bounds
$[0,1]$.
\end{corollary}

Theorem~\ref{thm:sampled_certificate} supplies, on one common DKW event,
simultaneous two-moment rectangles for every $w\in\mathcal W$, with radii
$\epsilon_{N,\alpha}$ and $2\epsilon_{N,\alpha}/e$. Optimizing
$f_\nu(\mu)=\nu/\mu-\ln\mu$ over each such rectangle therefore yields
profile-uniform propagated intervals while preserving joint coverage; the
interval is $[0,1]$ whenever its lower mean endpoint is zero.
Corollary~\ref{cor:sampled_moment_certificate} is a separate, fixed-profile
route: it applies direct Hoeffding bounds after $w$ is fixed, with radii
$\rho_{N,\alpha}$ and $\rho_{N,\alpha}/e$. It is tighter for empirical index
estimation but does not inherit the same unrestricted post-selection reuse.
This is the central sampling tradeoff:
\[
\boxed{\text{\small profile-uniform reuse}}
\qquad\text{versus}\qquad
\boxed{\text{\small fixed-profile tightness}}.
\]
A standard $O_{\mathbb P}(N^{-1/2})$ plug-in consistency result and proof are
retained in the supplementary material.

\subsection{Deterministic Certification Under Spectral Compression}

A large $\lambda_2$ precludes a sparse topological cut and provides a compact
handle on worst-case volume growth
\cite{vanmieghem2011graph,fiedler1973algebraic}.  The degree ratio converts
this degree-weighted growth into the counting measure used by the uniform pair
tail.  Exact and sampled routes act on the tail directly and therefore require
no degree-ratio factor.

Proposition~\ref{prop:spectral_nonidentifiability} closes the route from a
graph spectrum to universal point prediction: the same full spectrum supports
different query responses.  It simultaneously identifies the constructive
role of spectral information.  Expansion constrains a worst-case family of
compatible tails even though it does not select one exact member.  We derive
that deterministic certificate through the roadmap
\begin{equation}
\lambda_2
\overset{\text{Cheeger}}{\Longrightarrow}
\text{ball growth}
\Longrightarrow
\overline\tau(r)
\Longrightarrow J
\Longrightarrow I.
\label{eq:spectral_proof_roadmap}
\end{equation}
The spectral gap controls expansion, expansion controls a compatible-tail
envelope, and the one-moment relaxation transfers that envelope to a response-
share distortion certificate.  Each arrow preserves a valid upper guarantee
while discarding information, making its contribution to conservatism
explicit.

\begin{equation}
q:=\frac{\lambda_2}{2},\qquad
c_{n,\beta}:=\frac{n\beta}{2(n-1)},\qquad
\bar c_{n,\beta}:=e\,c_{n,\beta}.
\label{eq:explicit_spectral_constants}
\end{equation}
For $a,q>0$ and $H\geq0$, define
\begin{equation}
\Psi(a,q,H)=
\begin{cases}
\displaystyle
\frac{a(e^{-qH}-e^{-aH})}{a-q},&a\neq q,\\[5pt]
aHe^{-aH},&a=q.
\end{cases}
\label{eq:convolution_middle}
\end{equation}
The term $\Psi$ is the convolution artifact produced by combining Logistic
response decay at rate $a$ with spectral tail decay at rate $q$.
Define the response-failure envelope
\begin{equation}
\mathcal J(a,q,H):=
e^{-aH}
+\bar c_{n,\beta}\Psi(a,q,H)
+\bar c_{n,\beta}\frac{a}{a+q}e^{-qH},
\label{eq:J_envelope_definition}
\end{equation}
and the relative-entropy factor
\begin{equation}
g_\beta:=
\frac{\ln(8\beta)}
{1-\frac{1}{8\beta}}.
\label{eq:relative_entropy_factor}
\end{equation}

\begin{theorem}[Spectral Upper Bound]
\label{thm:spectral_bound}
For the uniform all-pairs prior, let
$\beta=\Delta/\delta$ and define
\begin{equation}
r_*:=
\max_{u\in V}\min\left\{r\in\mathbb Z_{\geq0}:
\operatorname{vol}(B_r(u))>
\frac{\operatorname{vol}(V)}{2}\right\}.
\label{eq:activation_radius}
\end{equation}
Then
\begin{equation}
r_*\leq
R_2(\lambda_2):=
1+\left\lfloor
\frac{\ln(n\beta/2)}
{\ln(1+\lambda_2/2)}
\right\rfloor .
\label{eq:explicit_activation_radius}
\end{equation}

When $h_0\geq r_*$, let $H=h_0-r_*$. Then
\begin{align}
I
&\leq
\frac{-\ln\!\left(
1-\min\left\{\mathcal J(a,q,H),
1-\frac{1}{8\beta}\right\}\right)}
{\ln M}
\label{eq:finite_spectral_upper_bound}\\
&\leq
\frac{g_\beta}{\ln M}\mathcal J(a,q,H)
\label{eq:linearized_spectral_upper_bound}\\
&\leq
\frac{C_I(1+aH)}{\ln M}
\exp\!\big(-\min\{a,\lambda_2/2\}H\big),
\label{eq:spectral_upper_bound}
\end{align}
where the explicit constant is
\begin{equation}
C_I=g_\beta(1+\bar c_{n,\beta}).
\label{eq:explicit_CI}
\end{equation}
\end{theorem}

For every finite simple connected graph with $n>16$, the active nonlinear
continuous certificate is analytically nonvacuous.  Indeed,
the truncation in \eqref{eq:finite_spectral_upper_bound} gives
$I_{\mathrm{cert}}\leq\ln(8\beta)/\ln M$. Since
$\beta=\Delta/\delta\leq n-1$ and $M=n(n-1)/2$, for $n>16$ one has
$8\beta\leq8(n-1)<M$, and hence $I_{\mathrm{cert}}<1$.

Theorem~\ref{thm:spectral_bound}  provides a worst-case certificate rather than a point estimate of $I$. The exponential form becomes active once the declared threshold exceeds the topology-dependent activation radius $r_*$, revealing a certificate-rate bottleneck in its asymptotic decay. Furthermore, any integer
$\widetilde r_*\geq r_*$ may substitute for $r_*$, yielding a valid though
potentially looser bound; this property enables the use of the scalar radius
$R_2(\lambda_2)$ in reverse design procedures.

\paragraph*{Rate interpretation.}
For fixed $a$ and $G$, the asymptotic decay rate of the exponential certificate
is $\min\{a,\lambda_2/2\}$.  Writing the bound as
$U(H)=C_I(1+aH)e^{-\gamma H}/\ln M$ with
$\gamma=\min\{a,\lambda_2/2\}$ gives
$-\partial\ln U/\partial h_0=\gamma-a/(1+aH)$; hence monotone decay is
guaranteed only on the decreasing branch and approaches rate $\gamma$
asymptotically.  This rate characterizes the certificate; the exact distortion
may follow a different slope, and $(a,h_0)$ define the service query.  The
corresponding expander-family convergence statement is retained in the
supplementary material.  Finite reverse design preserves the linear prefactor
in \eqref{eq:spectral_upper_bound}; its Lambert-$W$ sufficient margin and scalar
spectral-feasibility test are given in the supplementary material.

\subsubsection{Extension to nonuniform priors}
\begin{corollary}[Demand-Prior Extension]
\label{cor:prior_extension}
For the endpoint prior in Section~\ref{sec:endpoint_prior}, define
$\kappa_\pi=M\max_{k\in\Omega}\pi_k$ and
$\eta_\pi=\sum_{k\in\Omega:\,h_k\leq r_*}\pi_k$.
If $h_0\geq r_*$ and $\eta_\pi>0$, define
\begin{equation}
g_\pi:=
\frac{\ln(2/\eta_\pi)}{1-\eta_\pi/2}.
\label{eq:prior_direct_KL_factor}
\end{equation}
Then
\begin{equation}
I_\pi
\leq
\frac{\kappa_\pi g_\pi(1+\bar c_{n,\beta})}
{\ln(1/\pi_{\min})}
(1+aH)\exp\!\big(-\min\{a,\lambda_2/2\}H\big),
\label{eq:prior_spectral_bound}
\end{equation}
\end{corollary}

Corollary~\ref{cor:prior_extension} explicitly defines the scope of the
topology-side certificate. A concentrated endpoint prior introduces a larger
$\kappa_\pi g_\pi$ scaling factor, with the activation-mass dependence entering
logarithmically through $\ln(2/\eta_\pi)$. This traffic-side dependence cannot be
eliminated by topology statistics alone. The formal proof is detailed in
the supplementary material. In brief,
$\tau_r^{(\pi)}\leq\kappa_\pi\tau_r$ and
$A_\pi\geq\eta_\pi/2$; applying the secant bound for
$-\ln(1-J_\pi)$ on this activation interval and substituting the uniform
response-failure envelope yields \eqref{eq:prior_spectral_bound}.

\subsubsection{Finite-radius retained-information form}
\begin{corollary}[Finite-Radius Evaluation with a Diameter Upper Bound]
\label{cor:finite_radius_evaluation}
Let $\overline R_G\geq\operatorname{diam}(G)$ be any known integer upper bound
on the diameter and define
\begin{equation}
\overline\tau_r=
\begin{cases}
1,&r<r_*,\\
\min\{1,c_{n,\beta}(1-q)^{r-r_*}\},&r_*\leq r<\overline R_G,\\
0,&r\geq \overline R_G.
\end{cases}
\end{equation}
For the prior in Section~\ref{sec:endpoint_prior}, let
$\overline\tau_{r,\pi}=\min\{1,\kappa_\pi\overline\tau_r\}$ for
$r<\overline R_G$ and set $\overline\tau_{r,\pi}=0$ for
$r\geq\overline R_G$. Then the
topology-filtered mean response obeys
\begin{equation}
A_\pi\geq L_\pi:=
w(\overline R_G)+
\sum_{r=1}^{\overline R_G-1}
[w(r)-w(r+1)]
[1-\overline\tau_{r,\pi}],
\label{eq:finite_radius_response_floor}
\end{equation}
Then
\begin{equation}
I_\pi\leq
\min\left\{
1,\,
\frac{-\ln L_\pi}{\ln(1/\pi_{\min})}
\right\}.
\label{eq:finite_radius_imbalance}
\end{equation}
For the uniform all-pairs baseline, set $\kappa_\pi=1$ and replace
$\ln(1/\pi_{\min})$ by $\ln M$.
\end{corollary}

\begin{corollary}[Range-Aware Finite-Radius Refinement]
\label{cor:finite_radius_range_refinement}
Under Corollary~\ref{cor:finite_radius_evaluation}, let
$m=w(\overline R_G)$. For $0<m<1$, define
\begin{equation}
\begin{aligned}
t_m&=-\frac{m\ln m}{1-m},\\
\mathcal B(m,L)&=
\begin{cases}
t_m-1-\ln t_m,&L\leq t_m,\\[2pt]
t_m-\dfrac{t_m}{L}-\ln L,&L>t_m.
\end{cases}
\end{aligned}
\label{eq:range_aware_function}
\end{equation}
Then
\begin{equation}
I_\pi\leq
\min\left\{
1,
\frac{-\ln L_\pi}{\ln(1/\pi_{\min})},
\frac{\mathcal B(m,L_\pi)}{\ln(1/\pi_{\min})}
\right\}.
\label{eq:finite_radius_range_aware}
\end{equation}
If $m=1$, then $I_\pi=0$.
\end{corollary}

Corollaries~\ref{cor:finite_radius_evaluation} and
\ref{cor:finite_radius_range_refinement} define the finite-radius route evaluated
in Section~\ref{sec:experiments}.  The first retains the discrete integer-radius
tail envelope; the second additionally uses the finite response range through
$m=w(\overline R_G)$.  Their joint proof is given in the supplementary
material.
Choosing $\overline R_G=\operatorname{diam}(G)$ recovers the tightest form
within this construction. Early termination in the computation of $r_*$ can
reduce realized work only when a valid $\overline R_G$ is already available
from inventory constraints, a separate bound, or prior computation; otherwise
computing the exact diameter may remove that advantage.
When $w$ represents an operational upper envelope, $L_\pi\leq A_\pi$ establishes a
lower bound on that \emph{ceiling}, rather than a lower guarantee on the realized
score $S_\pi$. Consequently, operational safe rejection relies on the exact $A_\pi$
and the calibrated-envelope rule in \eqref{eq:operational_ceiling}.

\subsubsection{Sources of conservatism}
Three distinct sources of conservatism are embedded within the spectral bound.
First, substituting the scalar radius $R_2(\lambda_2)$ for the topology-derived
half-volume radius $r_*$ omits structural information beyond $(n,\beta,\lambda_2)$.
Second, substituting the continuous exponential envelope for the discrete
integer-radius spectral tail smooths out the underlying step structure. While
both relaxations maintain mathematical validity, finite-graph tightness may be
reduced.
Third, the optional one-moment relaxation omits the nonpositive term
$\mathbb E[w\ln w]/A$ to yield the nonlinear form
\eqref{eq:finite_spectral_upper_bound}, from which the closed-form linear
certificate is derived via the secant bound in
\eqref{eq:linearized_spectral_upper_bound}.
Accordingly, the continuous formulation and the finite-radius evaluation are
reported separately in Section~\ref{sec:experiments}, avoiding empirical curve
fitting or treatment of the bound as a point predictor.

\section{Certified Screening and Information-Aware Escalation}
\label{sec:engineering_implications}
The information--guarantee map supports a staged screening pipeline with two
distinct decisions.  Exact and sampled aggregate upper bounds can support
one-sided operational rejection when a calibrated service envelope is supplied.
Exact, sampled, finite-radius, and scalar distortion upper bounds can certify a
fixed structural tolerance.  Unresolved candidates proceed to traffic-,
routing-, capacity-, queueing-, or measurement-aware analysis.

\subsection{Calibration Contract for Safe Rejection}
\label{sec:operational_contract}
\begin{definition}[Calibrated Service Envelope]
\label{def:calibrated_envelope}
Let $\Xi$ denote a declared operating domain encompassing link technologies,
capacity classes, routing policies, and operating load ranges. Let
$s_k(\xi)\in[0,1]$ be a normalized beneficial service score for pair $k$ under
state $\xi\in\Xi$.  The declared profile is a valid simultaneous upper envelope
over $\Xi$ if
\begin{equation}
s_k(\xi)\leq w_k=w(h_k),
\qquad k\in\Omega,\quad \xi\in\Xi .
\label{eq:envelope_contract}
\end{equation}
\end{definition}

\paragraph*{Operational rejection rule.}
Under Definition~\ref{def:calibrated_envelope}, every admissible state satisfies
\begin{equation}
S_\pi(\xi):=\sum_{k\in\Omega}\pi_k s_k(\xi)
\leq \sum_{k\in\Omega}\pi_k w_k=A_\pi.
\label{eq:operational_ceiling}
\end{equation}
Consequently, $A_\pi<S_{\mathrm{tar}}$ excludes the aggregate target
$S_\pi\geq S_{\mathrm{tar}}$ within $\Xi$.
The inequality follows by multiplying \eqref{eq:envelope_contract} by
$\pi_k>0$ and summing over $k\in\Omega$.  It supplies an early
kill switch: a topology whose best calibrated envelope already lies below
$S_{\mathrm{tar}}$ can be rejected before full-stack evaluation.  Candidates
with $A_\pi\geq S_{\mathrm{tar}}$ advance to the next stage.  In parallel,
$U_I\leq I_{\mathrm{tar}}$ certifies the declared structural distortion
tolerance.

The versioned calibration artifact records the score definition, endpoint
class, operating domain $\Xi$, coverage statement, data interval, and response
profile.  A field violation or distribution shift triggers recalibration.  The
experiments in Section~\ref{sec:experiments} instantiate the structural inputs;
deployment supplies this calibration artifact when operational rejection is
required.

\begin{table}[!t]
\centering
\caption{Deployment contract for certified screening}
\label{tab:validity_contract}
\footnotesize
\begin{tabular}{p{0.21\columnwidth}p{0.68\columnwidth}}
\hline
Item & Required scope and failure semantics\\
\hline
Graph $G$ & Connected, static, undirected inventory graph; directed,
weighted, or time-varying use requires a new model.\\
Envelope $w$ & Versioned upper envelope for normalized score $s$ over
$\Xi$; a field violation invalidates the operational ceiling.\\
Endpoints $\Omega$ & Actual attachment pairs being audited; router-only
pairs are excluded unless deliberately declared.\\
Prior $\boldsymbol{\pi}$ & Planned or historical demand importance;
small $\pi_{\min}$ changes the index normalization, while concentrated
priors may loosen the spectral-prior extension.\\
Sampling & Endpoint pairs must be independent draws from the declared
prior; otherwise the finite-sample confidence statement does not apply.\\
Spectral family & Bounded degree ratio for size-independent constants;
large $\beta$ preserves validity but weakens tightness.\\
Decision & $A_\pi<S_{\mathrm{tar}}$ safely rejects; $U_I\leq I_{\mathrm{tar}}$
certifies the structural response-share distortion tolerance; all converses are
inconclusive.\\
\hline
\end{tabular}
\end{table}

The two thresholds have different provenance. $S_{\mathrm{tar}}$ may be an
externally defined operational target when the calibrated-envelope contract is
valid. By contrast, $I_{\mathrm{tar}}$ is a planning-policy tolerance for
prior-relative structural distortion under one fixed endpoint-prior and profile
version; it is neither a universal service threshold nor directly comparable
across different priors.

\subsection{Information-Aware Escalation}
The required fields have direct operational sources: $G$ comes from the
network inventory or controller, $(\Omega,\boldsymbol{\pi})$ from a
planned or historical traffic matrix, and the versioned envelope from
the service-calibration artifact.  Algorithm~\ref{alg:certified_screening}
turns the information--guarantee map into an executable decision path.  The
deterministic path begins with the scalar route and retains finite-radius or
complete-tail information only when the cheaper certificate is inconclusive.
Pair sampling supplies a parallel probabilistic path when a distance oracle is
available but exhaustive topology access is not.

\begin{algorithm}[!t]
\caption{Certified Topology Screening and Escalation}
\label{alg:certified_screening}
\footnotesize
\begin{algorithmic}[1]
\REQUIRE $G,(\Omega,\boldsymbol{\pi}),w,I_{\mathrm{tar}}$; optional calibrated
envelope over $\Xi$ and aggregate target $S_{\mathrm{tar}}$
\ENSURE \textsc{Safe Reject}, \textsc{Certified Structural Pass}, or
\textsc{Escalate}
\STATE Validate the graph, endpoint, prior, profile, and sampling contracts in
Table~\ref{tab:validity_contract}.
\STATE Obtain $U_I$ from the least-information valid route; refine scalar
$\rightarrow$ finite-radius $\rightarrow$ exact while the result is
inconclusive and richer topology information is available.
\STATE If exhaustive topology information is unavailable, use independent
pair samples to obtain the profile-uniform sampled $U_I$ and, when required,
the aggregate upper bound $U_A$.
\IF{$w$ is calibrated over $\Xi$ and an exact or sampled $U_A<S_{\mathrm{tar}}$}
    \RETURN \textsc{Safe Reject}
\ENDIF
\IF{$U_I\leq I_{\mathrm{tar}}$}
    \RETURN \textsc{Certified Structural Pass}
\ENDIF
\RETURN \textsc{Escalate} to routing, capacity, queueing, or measurement analysis
\end{algorithmic}
\end{algorithm}

Here $U_I=I_\pi$ and $U_A=A_\pi$ on the exact route.  On the sampled route,
Theorem~\ref{thm:sampled_certificate} supplies simultaneous confidence bounds
for both quantities.  The finite-radius and scalar routes provide deterministic
structural certificates; they escalate whenever those certificates do not
resolve the declared tolerance.  Thus \textsc{Certified Structural Pass} has a
precise distortion meaning, whereas \textsc{Safe Reject} additionally requires
the calibrated-envelope contract of Definition~\ref{def:calibrated_envelope}.

\subsection{Finite-Edit Recertification}
The minimal sufficient distance tail makes topology editing auditable.  After adding a
candidate edge, each updated pair distance is the minimum over the old path and
the two orientations through the new edge; exact or sampled readouts can then
be recomputed for the declared query.  A Fiedler sensitivity provides an
efficient candidate ranking, while the finite edit is accepted only after
recomputing its service certificate.  Section~\ref{sec:experiments} measures
the gap between these two roles.  The exact edge-update formula, family-wise
sampling rule, and reverse-design inversions are provided in the supplementary
material.

For the candidate ranking, assume that $\lambda_2$ is simple, let $\mathbf v$
be its unit-norm normalized-Laplacian eigenvector, and set
$x_k=v_k/\sqrt{d_k}$.  Adding infinitesimal weight $\varepsilon$ to a nonedge
$(i,j)$ gives the standard sensitivity identity
\begin{equation}
\left.\frac{d\lambda_2}{d\varepsilon}\right|_{\varepsilon=0}
=(x_i-x_j)^2-\lambda_2(x_i^2+x_j^2).
\label{eq:normalized_fiedler_derivative}
\end{equation}
A positive derivative ranks a local candidate; it does not certify the effect
of a finite unit-weight edit.

\section{Experimental Information--Guarantee Frontier}
\label{sec:experiments}

The experiments are organized around four questions aligned with the theory:
\emph{Q1. How much information is lost under topology compression?}
\emph{Q2. How does observation budget trade against sampling tightness?}
\emph{Q3. Why must finite spectral edits be recertified?}
\emph{Q4. Can public topology and demand data instantiate the declared inputs?}
Each question maps a theorem-level guarantee to an observable cost of
discarding topology information.

\subsection{Compression Cost}
\subsubsection{Protocol}
The evaluation audits the theoretical claims without fitting theorem constants.
For every graph, the exact unordered-pair distance histogram, $\lambda_2$, the
degree ratio, the diameter, and the topology-computed activation radius $r_*$
are computed. All uniform-prior response profiles evaluated on a given graph are
subsequently computed from the same exact all-pairs distance histogram.
Nonuniform-prior evaluations retain pair identities and construct the
corresponding prior-weighted distance histogram. These experiments test the
deterministic structural inequalities for each declared profile.

For an exact distortion value $I_c$ and a raw upper certificate $U_c$ on the
same configuration $c$, we define the additive certificate slack as
\begin{equation}
\operatorname{slack}(c;U):=U_c-I_c.
\label{eq:experimental_slack}
\end{equation}
The reported mean is taken over every configuration on which that route is
defined (all configurations for the finite-radius route and the active regime
for the three continuous spectral forms), before clipping $U_c$ to $[0,1]$.
Thus slack measures conservatism in the certificate itself; it is neither a
relative error nor a prediction residual. The finite-radius row uses the
range-aware refinement in
Corollary~\ref{cor:finite_radius_range_refinement}.
For finite-sample plots, where a nominal-confidence upper bound may fail on an
individual trial, the displayed upper-bound slack is
$\max\{0,U_c-I_c\}$ and empirical coverage is reported separately; this
prevents a coverage failure from being misread as negative conservatism.

The large-scale suite comprises 748 connected graphs across 11 distinct
families: paths, cycles, grids, chordal rings, barbells, random regular graphs,
Erd\H{o}s--R\'enyi graphs, Watts--Strogatz graphs, Barab\'asi--Albert graphs,
two-block stochastic block models, and random geometric graphs. Graph orders
are set to $n\in\{50,100,200,500,1000,2000\}$, with ten recorded base seeds for
each random configuration. Connected random realizations are obtained via a
maximum of 80 deterministic seed-offset retries. Among the 120
Erd\H{o}s--R\'enyi settings, 31 achieve connectivity upon a retry, while 31
remain disconnected after all 80 attempts; the latter are rendered connected
via deterministic component-bridging edges. The same repair procedure is
required for 9 of the 60 stochastic-block settings. These instances are
designated as connected or repaired realizations rather than unmodified
samples from the original ensembles. Parameter sweeps scan
\[
a\in\{0.01,0.025,0.05,0.1,0.25,0.5,1,2,4\}
\]
with $h_0$ positioned before, at, and after $r_*$, at the graph diameter, and
at far margins $H=h_0-r_*\in\{8,16,32\}$. This yields 66,456 exact
graph--profile configurations. The inclusion of low-$a$ values ensures
coverage of the response-limited regime $a<\lambda_2/2$, as restricting sweeps
to $a\geq0.25$ would place nearly all evaluated graphs within the
structure-limited regime.

\subsubsection{Validity and tightness}
\begin{table}[!t]
\centering
\caption{Large-scale stress test of the spectral certificate}
\label{tab:certificate_stress}
\begin{tabular}{lrrr}
\hline
Certificate form & Checks & Informative & Mean slack\\
\hline
Nonlinear continuous & 53,154 & 53,154 (analytic) & 0.3357\\
Secant-linearized & 53,154 & 18,539 (34.88\%) & 4.4919\\
Closed-form exponential & 53,154 & 9,590 (18.04\%) & 23.8847\\
Finite-radius, active subset & 53,154 & 52,511 (98.79\%) & 0.0353\\
Finite-radius evaluation & 66,456 & 64,843 (97.57\%) & 0.0622\\
\hline
\end{tabular}
\end{table}

Among the 53,154 configurations with an active margin $H\geq0$, the observed
positive violation count is zero for the response-failure, nonlinear
continuous, secant-linearized, and closed-form exponential bounds at a numerical
tolerance of $2\times10^{-8}$. Across all 66,456 configurations, the
finite-radius response floor and distortion bound similarly exhibit zero
observed violations. These counts verify the numerical implementation over the
evaluated domain; certificate informativeness and slack, rather than the absence
of numerical counterexamples alone, determine the empirical value of each
information route.

``Informative'' in Table~\ref{tab:certificate_stress} signifies that the raw
upper certificate, evaluated prior to clipping for presentation, remains strictly
less than one. Because every graph in this suite has $n\geq50$, the nonlinear
continuous certificate is informative by
the analytic observation following Theorem~\ref{thm:spectral_bound}; the
53,154/53,154 count is an
implementation consistency check rather than an empirical discovery. The
cospectral pair in Proposition~\ref{prop:spectral_nonidentifiability} supplies
the qualitative impossibility result: spectral compression cannot identify the
tail exactly in general. Table~\ref{tab:certificate_stress} supplies its
quantitative complement over the evaluated graph suite: it measures how much
certificate informativeness is lost at different compression levels. The
18.04\% informative rate of the closed-form exponential route quantifies the
combined effect of reducing a graph to the scalar inputs
$(n,\beta,\lambda_2)$ and applying the subsequent closed-form relaxations.  On
the same 53,154 active-regime configurations, the finite-radius route remains
informative in 98.79\% of cases; across the full suite its rate is 97.57\%.
The matched contrast measures guarantee loss under scalar compression and
analytical relaxation, not prediction error against the exact index.

\begin{figure*}[!t]
\centering
\includegraphics[width=\textwidth]{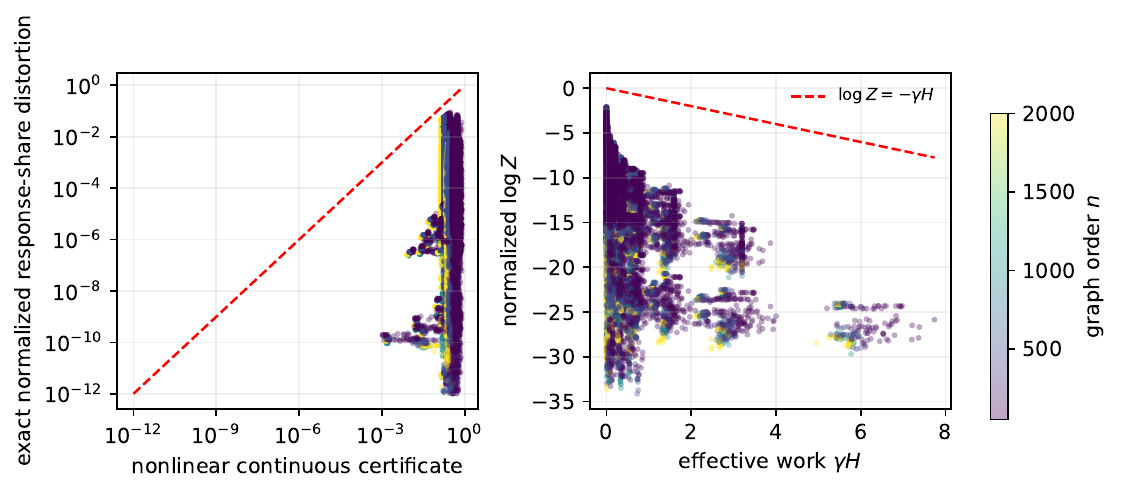}
\caption{Large-scale validation of the spectral certificate. The left panel
compares the exact normalized response-share distortion against the nonlinear continuous
certificate, where every data point lies below the diagonal. The right panel
normalizes the exact index by the $O(\beta\ln\beta)$ theorem prefactor. The
dashed line illustrates the theorem's exponential envelope $\log Z=-\gamma H$,
where $\gamma=\min\{a,\lambda_2/2\}$. Color coding indicates graph order.}
\label{fig:large_scale_envelope}
\end{figure*}

\begin{figure*}[!t]
\centering
\includegraphics[width=\textwidth]{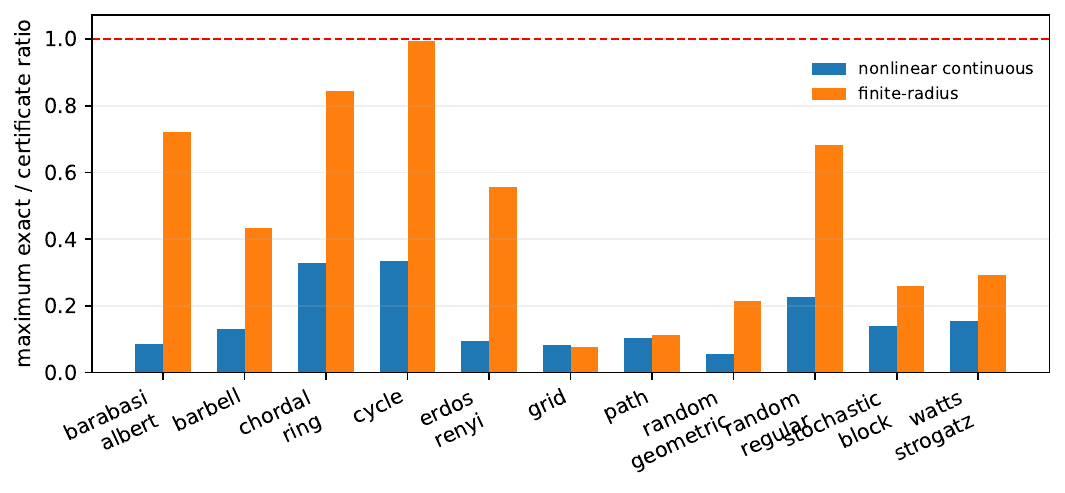}
\caption{Maximum observed exact-to-certificate ratio by graph family,
excluding values below the numerical resolution threshold of $10^{-12}$. A ratio
of unity indicates exact tightness. The nonlinear continuous certificate reaches
0.3332, whereas the finite-radius certificate achieves 0.9925 on cycles.}
\label{fig:large_scale_tightness}
\end{figure*}

The theorem-implied certificate ordering across six graph sizes and both bottleneck
regimes is verified in Figure~\ref{fig:large_scale_envelope} without empirical
constant fitting. Figure~\ref{fig:large_scale_tightness} localizes the losses:
three proof relaxations correspond to three identifiable mechanisms. Replacing
the topology-specific activation radius $r_*$ by the scalar radius
$R_2(\lambda_2)$ discards graph-specific volume-growth information; replacing
the discrete decay $(1-q)^r$ by $e^{-qr}$ discards stepwise tail structure; and
relaxing the signed-moment contribution $\nu/A$ to zero discards response-shape
information. The finite-radius ratio reaches 0.9925 on cycles, showing that the
transfer through a retained discrete tail can be nearly tight even though the
scalar closed form is often conservative. The matched 98.79\% versus 18.04\%
contrast therefore supplies mechanism-level evidence for the deterministic
compression branch, rather than only a comparison of two numerical formulas.

An auxiliary exhaustive small-graph validity audit, including nonuniform
endpoint priors, is reported in the supplementary material.

\subsubsection{Complementary response readouts}
\begin{figure*}[!t]
\centering
\includegraphics[width=\textwidth]{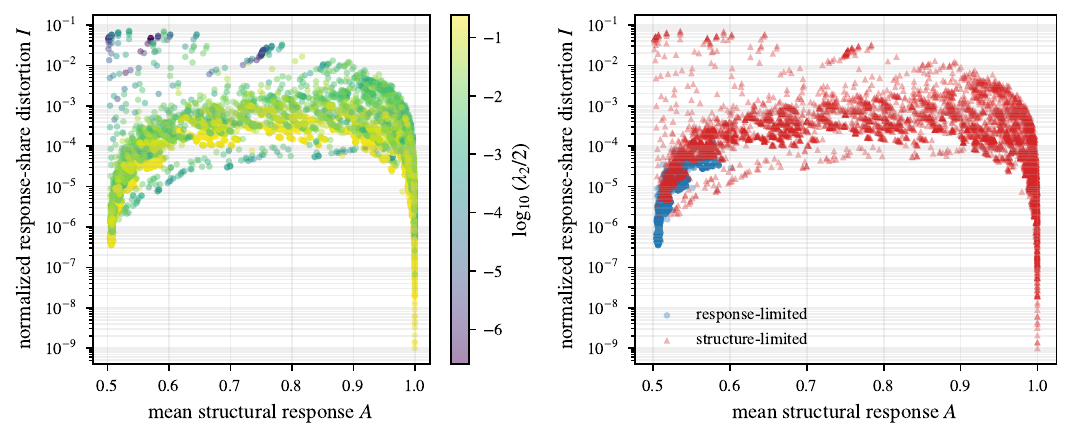}
\caption{Joint response level and prior-relative distortion at a fixed activation
margin of $H=2$. The left panel is colored by the structural exponent
$\lambda_2/2$, while the right panel separates response-limited and
structure-limited certificate regimes. The non-one-to-one relationship between
$A$ and $I$ motivates their joint use as the response-level and
response-concentration coordinates.}
\label{fig:joint_A_I}
\end{figure*}

For the uniform prior, the mean response level is expressed as
\[
A=\frac{1}{M}\sum_{\{u,v\}\in K}w_{uv}.
\]
Here, $A$ quantifies the mean level of the topology-conditioned global response,
whereas $(T,I)$ measure raw and normalized response-share distortion
relative to the pair prior.  Figure~\ref{fig:joint_A_I} shows why the two
coordinates are reported jointly: the same concentration can accompany
different response levels.  Equation~\eqref{eq:operational_ceiling} gives
$A$ an operational-ceiling interpretation under the calibration contract in
\eqref{eq:envelope_contract}.

The scalar-only activation radius $R_2(\lambda_2)$ is valid but highly
conservative: across all 748 graphs in the large-scale suite, it exceeds the
actual diameter in every instance. Together with the
18.04\% informative rate in Table~\ref{tab:certificate_stress}, this confirms
the scalar expression as the most compressed worst-case route; finite-radius
evaluation retains the topology-specific information used in the main
numerical audits.

\subsection{Finite Spectral Edits Require Re-Certification}
The separation is substantial:
\[
\boxed{
\begin{gathered}
204\ \text{positive-sensitivity edits}\\[-1pt]
142\ \text{without mean-certificate improvement}
\end{gathered}}
\]
The finite-edit audit uses nine public topology maps and six fixed response
profiles per map.  At each sequential edit state, it ranks positive-sensitivity
nonedges and recomputes the top 12 candidates.  This produces 204
state--candidate evaluations, representing 187 unique static edge identities;
an edge identity may reappear after the topology changes.  For every evaluation
we add one unit-weight edge and recompute $\lambda_2$, all six finite-radius
certificates, and all six exact indices.  This separates a local spectral
derivative from the finite response-aware decision it is intended to screen.

All 204 edits increase $\lambda_2$, yet 69.6\% fail to lower the recomputed
mean certificate.  None increases the mean exact index, so the result identifies
insufficient improvement evidence rather than service degradation.  A positive
Fiedler derivative is therefore useful for ranking candidates and insufficient
as an acceptance test for a finite edit.

Two structural mechanisms explain this separation.  First, the derivative in
\eqref{eq:normalized_fiedler_derivative} is a first-order perturbation of the
current Fiedler mode, whereas a unit-weight edit is finite and may leave the
remote endpoint pairs governing the long-range distance tail unchanged.
Second, the certificate depends jointly on $\lambda_2$, the activation radius
$r_*$, and the degree ratio $\beta=\Delta/\delta$.  An added edge can increase
$\Delta$ without increasing $\delta$, enlarging $\beta$ and its certificate
prefactors enough to offset part of the spectral-gap gain.  Recomputing the
finite-radius certificate captures both effects; the sign of the local
$\lambda_2$ derivative alone does not.

\begin{figure*}[!t]
\centering
\includegraphics[width=\textwidth]{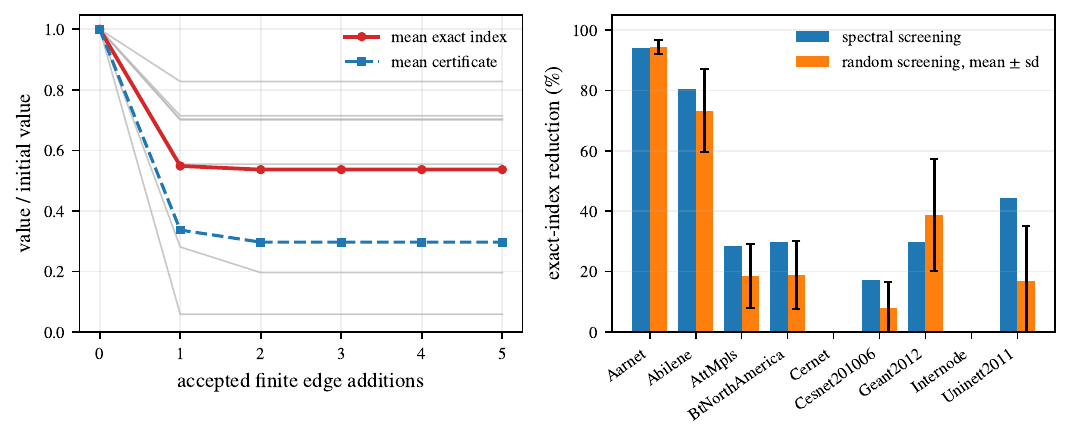}
\caption{Finite topology edits separate spectral screening from service-aware
acceptance.  Left: normalized trajectories after recomputing and accepting
finite edits; thin lines show individual topologies.  Right: final exact-index
reduction from certificate-revalidated spectral screening and 30
budget-matched random repetitions.  The Fiedler derivative proposes
candidates; the recomputed certificate decides.}
\label{fig:fiedler_recertification}
\end{figure*}

We accept an edge only when all six certificates are nonworsening and their
mean strictly decreases.  The procedure accepts eight edges across the nine
maps; the unweighted mean of the per-topology relative exact-index reductions
is 36.06\%, compared with 29.87\% over 30 budget-matched random repetitions.
It exceeds the random mean on five maps for the exact index and six maps for the
certificate.  An exhaustive exact route evaluates 40,150 candidates, accepts
45 edges, and yields a 75.37\% unweighted mean per-topology relative
exact-index reduction, providing a higher-information reference point.
Figure~\ref{fig:fiedler_recertification} summarizes the accepted-edit
trajectories and the budget-matched random comparison.

\subsection{Public Topology and Prior Replay}
\subsubsection{IP-layer topology maps}
Nine primary-provenance IP-layer networks from the Internet Topology Zoo
\cite{knight2011topologyzoo} are evaluated: AARNET, Abilene, ATT North America,
BT North America, Cernet, CESNET, GEANT, Internode, and Uninett. These graphs
contain 11--69 points of presence and 14--96 simplified undirected links.
Across 156 graph--profile configurations, the finite-radius certificate yields
zero observed violations, remains informative in all instances, and exhibits
a mean slack of 0.0819.

The topology maps instantiate inventory graphs and candidate attachment
locations.  They test the finite-radius structural certificate across measured
network geometries under fixed declared profiles.

\subsubsection{Demand-Prior Replay}
To evaluate the nonuniform-prior extension using operational dataset fields,
the public SNDlib Abilene instance \cite{orlowski2010sndlib} is utilized. It
contains 12 nodes, 15 links, and 132 directed traffic demands. The two
directional demands for each endpoint pair are summed and normalized to
construct the prior $\boldsymbol{\pi}$ and define endpoint importance weights
for this replay.

The resulting demand prior exhibits
$\pi_{\min}=2.93\times10^{-4}$,
$\max_k\pi_k=0.27032$, and $\kappa_\pi=17.841$.
For $a=1$ and $h_0=r_*=3$, the demand-weighted exact index evaluates to
$I_\pi=0.01348$, compared to $0.02155$ under the uniform prior, while the
corresponding mean responses evaluate to $A_\pi=0.55102$ and $0.60198$,
respectively. The corresponding unnormalized divergences are approximately
$0.10966$ and $0.09029$. Their ordering reverses after normalization,
illustrating the normalization sensitivity. The two index values employ distinct prior-specific normalizations,
namely $\ln(1/\pi_{\min})$ and $\ln M$. Consequently, their comparison
illustrates how the declared endpoint population alters the underlying object
under evaluation, rather than providing a prior-invariant ranking of identical
divergences.
The spectral finite-radius upper certificate yields $0.06554$, which tightens
to $0.04443$ when incorporating the exact demand-weighted distance tail.
Thus, the endpoint prior materially alters the evaluated object, while its
concentration factor increases the spectral certificate bound as specified by
Corollary~\ref{cor:prior_extension}.

The instance provides a reproducible replay of demand-weighted endpoint fields
and the resulting decision logic.  With the declared profile independently
calibrated as an upper envelope, any aggregate target
$S_{\mathrm{tar}}>0.55102$ would be safely rejected, whereas a smaller target
would remain operationally inconclusive. For a structural response-share-
distortion target of
$I_{\mathrm{tar}}=0.05$ (an illustrative planning-policy tolerance for this
fixed prior and query), the spectral finite-radius certificate value of
$0.06554$ proves inconclusive, whereas the second-stage exact-tail value of
$0.04443$ certifies the target.  This replay instantiates the
information--guarantee map and the two one-sided decision semantics defined in
Section~\ref{sec:engineering_implications}; the corresponding workflow figure
is retained in the supplementary material.

\subsection{Profile-Uniform Sampling and Tightness}
Theorem~\ref{thm:sampled_certificate} and
Corollary~\ref{cor:sampled_moment_certificate} are audited across all 748
graphs in the large-scale suite. For every graph, six declared profiles combine
$a\in\{0.1,1,4\}$ with $H=h_0-r_*\in\{0,4\}$. For each profile and sample size
$N\in\{100,400,1600,6400\}$, 100 independent uniform pair samples are drawn with
replacement at $\alpha=0.05$. This generates 17,952 graph--profile--sample-size
configurations and 1,795,200 sampling trials across all 11 graph families.

\begin{figure*}[!t]
\centering
\includegraphics[width=\textwidth]{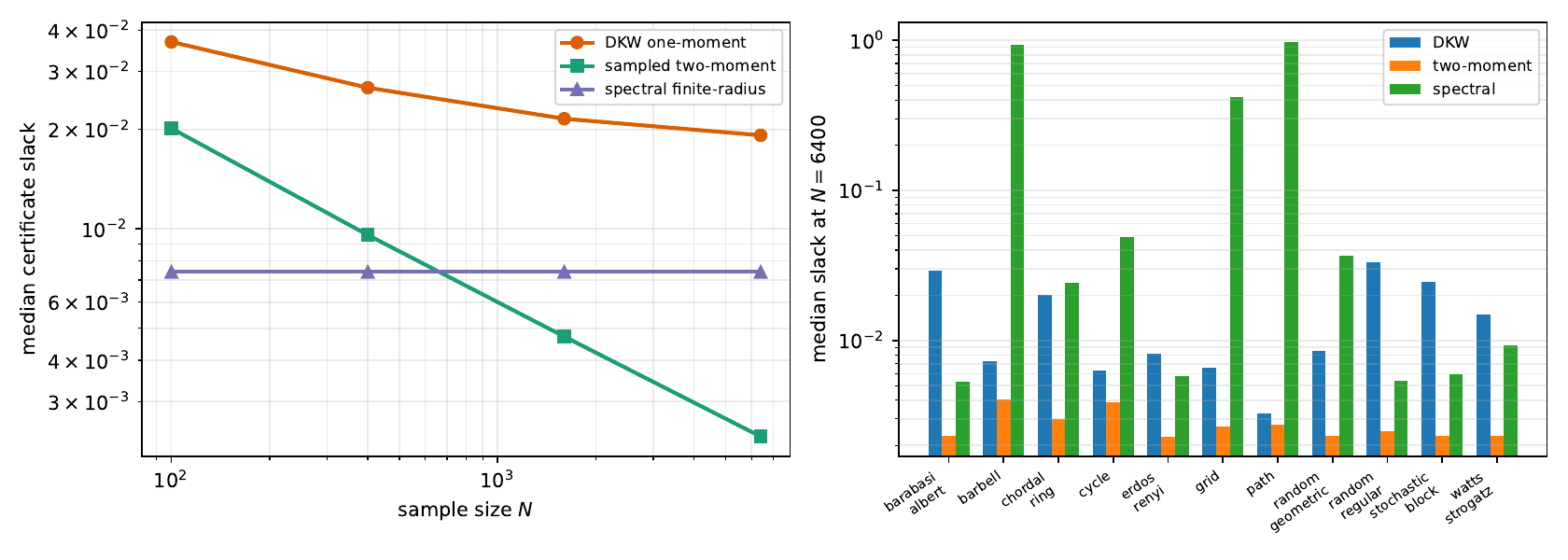}
\caption{Large-scale finite-sample audit across 748 graphs and six declared
profiles per graph. Left: median certificate slack versus sample size, where
the spectral finite-radius baseline remains sample-size independent. Right:
family-wise median slack at $N=6400$. The two-moment certificate preserves the
exact signed response moment from Theorem~\ref{thm:universal_transfer}.}
\label{fig:sampled_certificate_large_scale}
\end{figure*}

The mean empirical coverage of the uniform DKW tail event reaches $99.12\%$.
Mean coverage of the derived DKW index upper bound reaches $99.9988\%$, and
mean coverage of the two-moment interval reaches $99.9996\%$; no index-bound
setting falls below the nominal $95\%$ coverage threshold. Median two-moment
slack decreases from $0.02016$ at $N=100$ to $0.00235$ at $N=6400$.
At $N=6400$, this slack is $68.3\%$ smaller than the spectral finite-radius
median slack of $0.00741$. Conversely, the one-moment DKW slack approaches
the relaxed $-\ln(1-J)$ functional, remaining at $0.01921$. Thus,
Fig.~\ref{fig:sampled_certificate_large_scale} confirms both theoretical
claims: sampling remains valid across heavy-tailed, long-diameter, community,
geometric, and random-graph families, while preserving the signed response
moment is essential for achieving tight bounds.

The large-scale audit above deliberately predeclares six profiles per graph so
that fixed-profile and profile-uniform routes can be compared on the same
configurations. A separate one-sample demonstration in the supplementary
material scans 4,331 Logistic profiles after the sampled tail is fixed and
visualizes their joint DKW-derived envelope. It isolates the distinctive
post-selection guarantee of Theorem~\ref{thm:sampled_certificate} without
introducing another graph-family experiment.

As a complementary point-estimation audit, the unnormalized moment identity
underlying \eqref{eq:direct_KL_reduction} is evaluated on the
same seeded small-world graph. Across 400 repetitions, sample sizes of
$N=100,400,1600,6400$ yield divergence RMSEs of $0.01073,0.00531,0.00265,$ and
$0.00133$, respectively. The product of RMSE and $\sqrt N$ remains bounded
between 0.1060 and 0.1073, consistent with the fixed-profile
$O_{\mathbb P}(N^{-1/2})$ result proved in the supplementary material. This
RMSE evaluation applies to a point estimator and does not constitute a
finite-sample coverage guarantee.

\section{Conclusion}
\label{sec:conclusion}
This paper establishes the prior-weighted pair-distance tail as the minimal
sufficient representation connecting network topology to monotone global
response queries.  Tail integration recovers the aggregate response and
prior-relative Theil--T distortion exactly, while distributional necessity
shows that every exact representation for the full response class must
preserve the same distance-law distinctions.

The cospectral counterexample draws the corresponding information boundary:
even the full normalized-Laplacian spectrum supports different distance tails
and opposite response rankings.  The information--guarantee map turns that
limit into constructive procedures.  Complete distances give exact evaluation;
one sampled distance set supports profiles chosen after sampling; and the
deterministic compression branch moves from finite-radius geometry to the
closed-form scalar tuple $(n,\beta,\lambda_2)$ with asymptotic rate
$\min\{a,\lambda_2/2\}$.

The experiments measure the guarantees retained by these representations.  On
the same 53,154 active-regime configurations, finite-radius retention is
informative in 98.79\% of cases, compared with 18.04\% for the scalar closed
form.  Likewise, 142 of 204 top-ranked positive-sensitivity candidate
evaluations fail to improve the recomputed mean certificate.  Positive
first-order Fiedler sensitivity therefore cannot certify improvement after a
finite unit-weight edit; post-edit recertification is required whenever a
guaranteed certificate improvement is claimed.

The resulting workflow allocates analysis effort according to information
need: compressed certificates screen first, sampled or exact tails resolve
inconclusive cases, and full-stack models receive the surviving candidates.
When the response profile is supplied as an independently calibrated upper
envelope, the same transfer adds a one-sided safe-rejection rule.  Distance
tails thereby provide both the mathematical interface and the control point for
service-aware topology screening.

\section*{Data Availability Statement}
Public topology maps were obtained from the Internet Topology Zoo, and the
demand-weighted evaluation utilized the public SNDlib Abilene dataset. Processed
topology metadata, fixed random seeds, endpoint-prior tables, audit summaries,
theorem-validation tables, and reproduction scripts are provided in the
accompanying \texttt{reproducibility\_artifact.zip}.

\section*{Acknowledgment}
Gratitude is expressed to the maintainers of the Internet Topology Zoo and
SNDlib for making their datasets publicly accessible.

\clearpage
\twocolumn[\begin{@twocolumnfalse}\begin{center}\Large\bfseries Supplementary Material\end{center}\vspace{0.6em}\end{@twocolumnfalse}]
\setcounter{section}{0}
\setcounter{equation}{0}
\setcounter{figure}{0}
\setcounter{table}{0}
\renewcommand{\thesection}{S\arabic{section}}
\renewcommand{\theequation}{S\arabic{equation}}
\renewcommand{\thefigure}{S\arabic{figure}}
\renewcommand{\thetable}{S\arabic{table}}

\section*{Scope}
This supplement accompanies ``A Prior-Weighted Pair-Distance Tail Framework for Certified Pre-Deployment Network Topology Screening.'' It provides auxiliary
consequences, detailed proofs, audits, and visualizations supporting the main
manuscript. It uses the notation,
assumptions, and numbering of the main manuscript. The intervention and reverse-
design material is retained for traceability but is not claimed as a separate
contribution.

\section{Supporting Results Moved from the Main Text}
The following results remain part of the formal record but are secondary to the
main exact--sampled--spectral transfer chain.

\begin{proposition}[Sensitivity of Minimum-Mass Normalization]
\label{prop:normalization_sensitivity}
Fix a positive-response instance with divergence $D>0$. Extend its endpoint
prior by an endpoint of mass $\varepsilon>0$, rescale the original prior by
$1-\varepsilon$, and give the new endpoint any fixed positive response. As
$\varepsilon\downarrow0$, the unnormalized divergence of the extended instance
converges to $D$, whereas its normalization by
$\ln(1/\pi_{\min})$ converges to zero whenever the new endpoint realizes
$\pi_{\min}=\varepsilon$.
\end{proposition}
\begin{proof}
The aggregate response and every original response share vary continuously in
$\varepsilon$, while the new response share is $O(\varepsilon)$. Hence its
relative-entropy contribution is $O(\varepsilon|\ln\varepsilon|)$ and the full
divergence converges to $D$. In contrast,
$\ln(1/\pi_{\min})=\ln(1/\varepsilon)\to\infty$, proving the claim.
\end{proof}

\begin{proposition}[Fixed-Profile Sampling Consistency]
\label{prop:sampling_consistency}
For a fixed graph and response profile, let $W=w(H)$,
$\mu=\mathbb E[W]$, and $\nu=\mathbb E[W\ln W]$. Then
\begin{equation}
I=\frac{\nu/\mu-\ln\mu}{\ln M},
\label{eq:moment_identity}
\end{equation}
and the plug-in estimator based on $N$ independently sampled node pairs obeys
$|\widehat I_N-I|=O_{\mathbb P}(N^{-1/2})$.
\end{proposition}

\begin{corollary}[Convergence on Expander Families]
\label{cor:expander_convergence}
Let $\{G_n\}$ have uniformly bounded degree ratio and
$\lambda_2(G_n)\geq\mu_0>0$. Fix $a>0$ and suppose that, for some $\eta>0$,
$h_0(n)-r_*(G_n)\geq\eta\ln n$ for all sufficiently large $n$. Then
$I(a,h_0(n);G_n)\to0$ as $n\to\infty$.
\end{corollary}
\begin{proof}
The degree-ratio and spectral-gap assumptions keep the constants and the
certificate decay exponent in Theorem~\ref{thm:spectral_bound} uniformly
bounded away from zero. Substituting $H\geq\eta\ln n$ into
\eqref{eq:spectral_upper_bound} gives a logarithmic prefactor times a negative
power of $n$, divided by $\ln M$, which converges to zero.
\end{proof}

\section{Auxiliary What-If Evaluation and Candidate Screening}
For a candidate nonedge $e=\{i,j\}$, let $G+e$ denote the graph after adding
an unweighted edge and let $h_e$ be its shortest-path metric.

\begin{proposition}[Exact Single-Edge Distance Update]
\label{prop:single_edge_distance_update}
For every endpoint pair $\{u,v\}$,
\begin{equation}
\begin{aligned}
h_e(u,v)=\min\{&
h(u,v),\ h(u,i)+1+h(j,v),\\
&h(u,j)+1+h(i,v)\}.
\end{aligned}
\label{eq:single_edge_distance_update}
\end{equation}
Consequently, the exact post-edit values $A_\pi(G+e)$,
$\nu_\pi(G+e)$, and $I_\pi(G+e)$ follow from
Theorem~\ref{thm:universal_transfer} without recomputing an eigensystem.
\end{proposition}
\begin{proof}
Any simple shortest path in $G+e$ either avoids the new edge or uses it
exactly once, in one of its two orientations. The three cases in
\eqref{eq:single_edge_distance_update} are therefore exhaustive and attainable.
\end{proof}

For a lower-dimensional candidate screen, assume that $\lambda_2$ is simple,
let $\mathbf v$ be its unit-norm normalized-Laplacian eigenvector, and set
$x_k=v_k/\sqrt{d_k}$. If a nonedge $(i,j)$ is added with infinitesimal weight
$\varepsilon$, the standard sensitivity identity \cite{albright2022edge} is
\begin{equation}
\left.\frac{d\lambda_2}{d\varepsilon}\right|_{\varepsilon=0}
=(x_i-x_j)^2-\lambda_2(x_i^2+x_j^2).
\label{eq:supp_normalized_fiedler_derivative}
\end{equation}
A positive score guarantees an increase in $\lambda_2$ only for sufficiently
small positive $\varepsilon$. After a finite unit-weight edit, the full
certificate must be recomputed: $\lambda_2\uparrow$ does not imply that the
topology-conditioned response certificate or exact index improves.

The exact route was audited on nine public topology maps under six fixed
profiles, five sequential edits, and 40,150 candidate evaluations. It accepted
45 edges and achieved a 75.37\% unweighted mean of the nine per-topology
relative exact-index reductions. A separate audit recomputed the 12
highest-scoring positive-derivative nonedges after each accepted edit, producing
204 state--candidate evaluations representing 187 distinct
$(\text{topology},i,j)$ identities. Every evaluated unit-weight addition
increased $\lambda_2$, yet 142 of the 204 evaluations did not improve the
recomputed mean spectral certificate. Accepting only finite edits that improved
all six recomputed certificates admitted eight edges. Its corresponding
unweighted mean per-topology exact-index reduction was 36.06\%, compared with
29.87\% for a 30-repeat budget-matched random baseline; it exceeded that random
mean on five of nine maps for the exact index and six of nine for the
certificate. These auxiliary results support candidate generation and post-edit
recertification, not a topology-optimization contribution.

A companion factor-separation audit holds each of nine public topology maps
and $h_0=r_*$ fixed while varying $a$. The exact index is nondecreasing in $a$
on all nine maps even though $\lambda_2$, global efficiency, and uniform mean
distance do not change. This is query sensitivity, not a topology change. The
second panel instead holds all six profiles fixed while evaluating accepted
edge additions. Together the panels prevent the certificate-rate distinction
from being misread as a recommendation to tune the response profile.

\begin{figure*}[!t]
\centering
\includegraphics[width=0.90\textwidth]{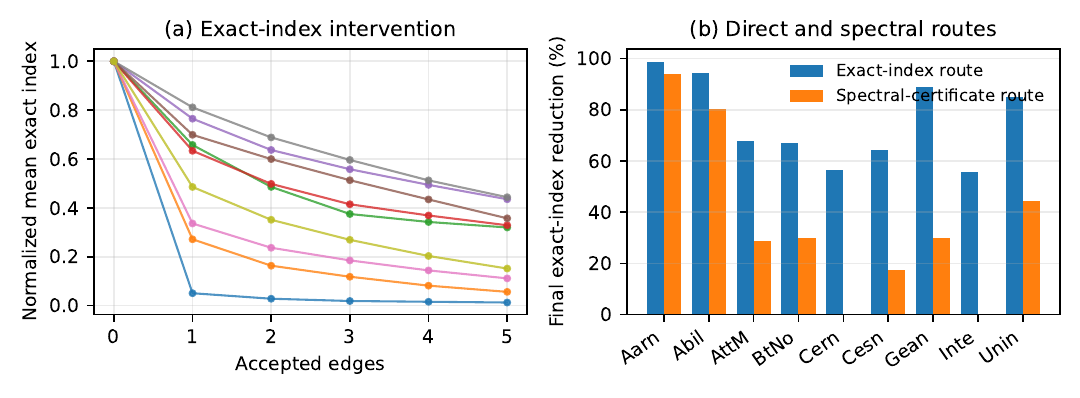}
\caption{Direct and spectral intervention routes on nine public topologies.
Left: exact-index trajectories under exhaustive distance-response evaluation.
Right: final exact-index reduction achieved by the direct route and the
Fiedler-screened spectral-certificate route. The direct route evaluates every
candidate nonedge, whereas the spectral route screens 12 candidates per step.}
\label{fig:supp_direct_intervention}
\end{figure*}

Figure~\ref{fig:supp_direct_intervention} visualizes this auxiliary audit.

\begin{figure*}[!t]
\centering
\includegraphics[width=0.90\textwidth]{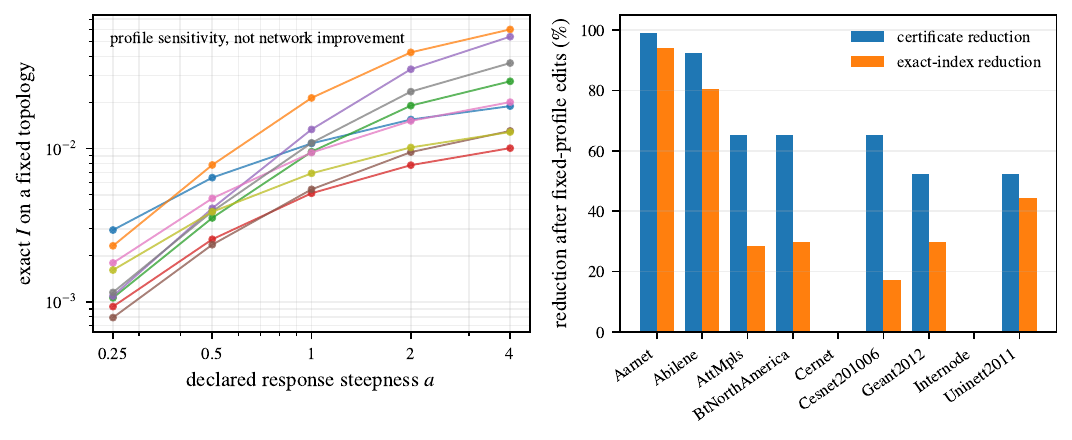}
\caption{Separation of service and topology factors. Left: varying $a$ on a
fixed topology alters the declared query. Right: fixed-profile,
certificate-accepted topology modifications reduce both the finite-radius
certificate and the exact normalized response-share distortion.}
\label{fig:supp_factor_separation}
\end{figure*}

Figure~\ref{fig:supp_factor_separation} separates declared-profile sensitivity
from changes caused by accepted topology interventions.

\section{Auxiliary Operational Decision Workflow}
\begin{figure}[!t]
\centering
\includegraphics[width=0.5\textwidth]{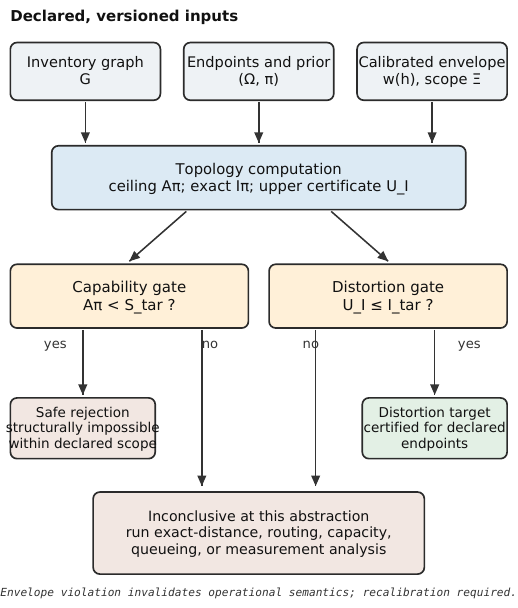}
\caption{Two one-sided decisions and their failure semantics. The aggregate
ceiling can rule out a target only under an independently calibrated envelope.
The distortion gate certifies a fixed-prior structural tolerance. All
inconclusive cases escalate to information outside the topology abstraction.}
\label{fig:operational-workflow}
\end{figure}

Figure~\ref{fig:operational-workflow} records the optional operational semantics
separately from the structural distance-tail theory. The aggregate rejection
gate requires an independently validated upper envelope; the distortion gate
certifies only the declared structural planning tolerance.

\section{Auxiliary Distance-Tail Cross-Check}
When a shortest-path inventory already supplies one tail value, the following
non-spectral certificate can be used after an inconclusive scalar route.
\begin{proposition}[Data-Driven Structural Certificate]
\label{prop:data_driven_cert}
For any partition radius $0<r\leq h_0$, let
$B_r=\tau_r+e^{-a(h_0-r)}$. Then $J\leq B_r$. If $B_r<1$,
\begin{equation}
I\leq\frac{-\ln(1-B_r)}{\ln M}.
\label{eq:data_certificate_exact}
\end{equation}
In particular, if $B_r\leq1/2$,
\begin{equation}
I\leq\frac{2}{\ln M}
\left[\tau_r(G)+e^{-a(h_0-r)}\right].
\end{equation}
If $B_r\geq1$, this certificate is vacuous.
\end{proposition}
The result bounds the declared structural index from stored shortest-path
statistics; it does not certify realized system performance. Its proof appears
with the remaining auxiliary derivations below.

\section{Auxiliary Exhaustive Small-Graph Audit}
All labeled graphs on three to five vertices are enumerated, together with
6,000 sampled labeled six-vertex masks. These yield 5,501 distinct masks and
4,432 connected six-vertex graphs, for 5,202 connected graphs in total. Each
graph is evaluated under the uniform all-pairs prior and two nonuniform priors
on strict endpoint subsets. Across 15,606 priors, 202,878 monotone service
configurations, and 140,454 Logistic-convolution checks, the maximum positive
violation of the activation-radius, pair-tail, response-floor, KL, and
convolution inequalities is zero at numerical tolerance $2\times10^{-9}$.

\section{Auxiliary Reverse-Design Consequences and Audit}
\begin{corollary}[Auxiliary Certified-Threshold Inversion]
\label{cor:reverse_design_h0}
Let $\gamma=\min\{a,\lambda_2/2\}$ and
$\epsilon=I_{\mathrm{tar}}\ln M/C_I$. If the target is not already certified
at $H=0$, then a sufficient threshold margin on the decreasing branch is
\begin{equation}
H\geq
-\frac{1}{\gamma}
W_{-1}\!\left(
-\frac{\gamma}{a}\epsilon e^{-\gamma/a}
\right)-\frac{1}{a},
\label{eq:reverse_h_lambert}
\end{equation}
where $W_{-1}$ is the decreasing real branch of the Lambert $W$ function and
$h_0=r_*+H$.
\end{corollary}

\begin{corollary}[Auxiliary Scalar Spectral-Feasibility Test]
\label{cor:reverse_design_lambda2}
For fixed $(a,h_0,n,\beta)$ and planning tolerance $I_{\mathrm{tar}}$, let
\[
R(\lambda)=
1+\left\lfloor
\frac{\ln(n\beta/2)}{\ln(1+\lambda/2)}
\right\rfloor .
\]
Any $\lambda\in(0,2]$ satisfying $h_0\geq R(\lambda)$ and
\begin{equation}
\begin{aligned}
&\frac{C_I[1+a(h_0-R(\lambda))]}{\ln M}\\[-2pt]
&\quad\times
\exp\!\left[-\min\{a,\lambda/2\}(h_0-R(\lambda))\right]
\leq I_{\mathrm{tar}}
\end{aligned}
\label{eq:reverse_lambda_feasibility}
\end{equation}
is feasible for the scalar certificate. This is a feasible-set test, not
necessarily a monotone threshold in $\lambda$, because both the integer
activation radius and exponential rate vary with $\lambda$.
\end{corollary}

These are algebraic inversions of the main scalar certificate. They do not make
profile choice or topology optimization an additional contribution.

\begin{figure*}[!t]
\centering
\includegraphics[width=0.90\textwidth]{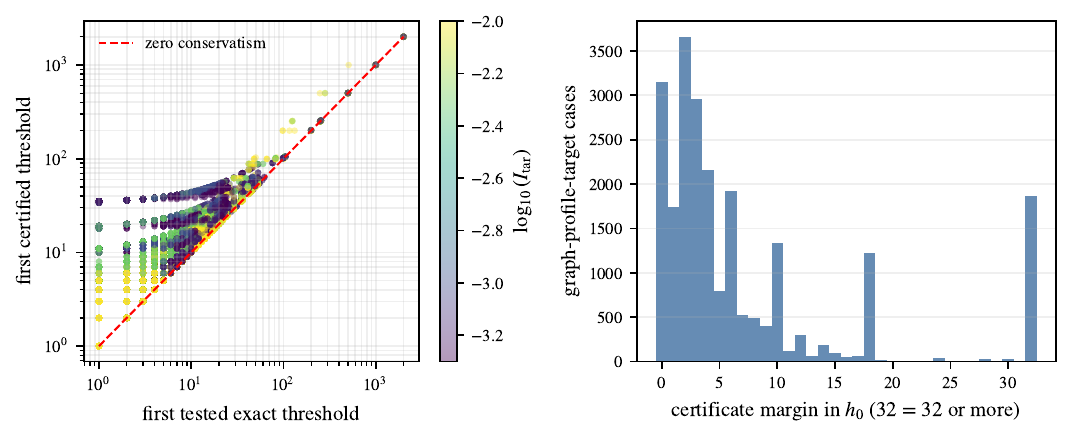}
\caption{Auxiliary reverse-design audit across 23,255
graph--profile--target cases. Left: initial tested exact threshold versus initial
certified threshold. Right: sufficient-threshold margin, with margins of 32 or
greater grouped in the final bin.}
\label{fig:reverse_design}
\end{figure*}

For target thresholds
$I_{\mathrm{tar}}\in\{10^{-2},5\times10^{-3},10^{-3},5\times10^{-4}\}$, the
audit records the first tested $h_0$ at which the exact index crosses the target
and the first threshold at which the finite-radius certificate proves it.
Across 23,255 graph--profile--target cases, no certified crossing precedes the
corresponding exact tested crossing. The median sufficient margin is four hops,
while the largest reaches 491 hops on an extreme long-distance topology. This
experiment quantifies the conservatism of an auxiliary sufficient test; it does
not make inverse topology design a separate contribution.
Figure~\ref{fig:reverse_design} reports the crossing and margin distributions.

\section{Auxiliary Sampled What-If Rule}
For a fixed family consisting of baseline $G$ and $C$ candidate edges declared
before the sampled responses are inspected, assign failure probability
$\alpha/(C+1)$ to each fixed-profile moment interval. A union bound gives joint
coverage at least $1-\alpha$, so
\begin{equation}
U^{\mathrm{mom}}_{N,\alpha/(C+1)}(G+e)
<
L^{\mathrm{mom}}_{N,\alpha/(C+1)}(G)
\label{eq:direct_intervention_acceptance}
\end{equation}
certifies $I_\pi(G+e)<I_\pi(G)$ at family-wise confidence $1-\alpha$.
Candidates that do not pass this test may be screened by their upper bounds but
are not certified improvements. In repeated adaptive rounds, both the candidate
family and per-round error budget must be fixed before that round's data are
inspected, and the total error budget must be allocated across rounds.

\section{One-Sample Profile-Uniform Demonstration}
\begin{figure*}[!t]
\centering
\includegraphics[width=0.92\textwidth]{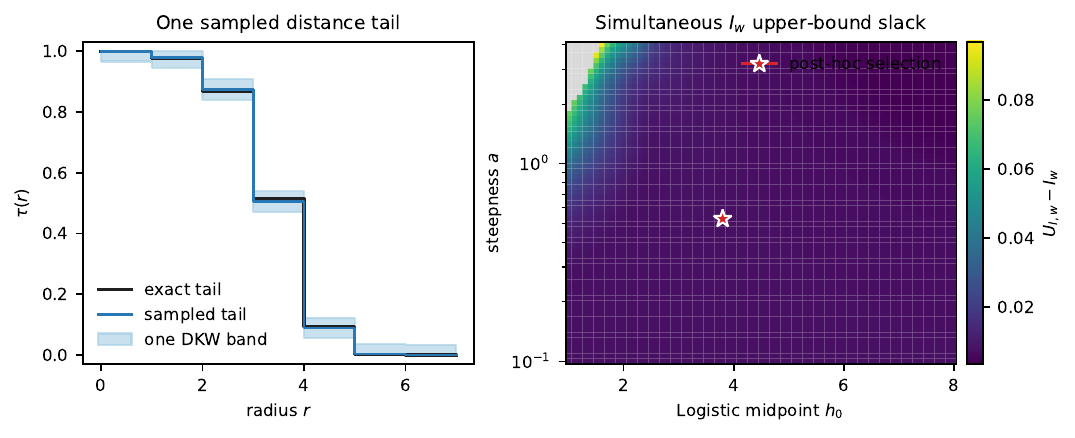}
\caption{Profile-uniform reuse of one sampled distance tail. Left: the single
empirical tail and its DKW band. Right: simultaneous upper-bound slack over a
post-hoc grid of $(a,h_0)$ queries; gray cells are valid but vacuous. The star
marks a sample-dependent profile selected after the grid was evaluated. No
profile-wise union bound is used.}
\label{fig:profile_uniform_sampling_demo}
\end{figure*}

Figure~\ref{fig:profile_uniform_sampling_demo} isolates the post-selection
property of Theorem~\ref{thm:sampled_certificate}. It reuses the seeded
200-node small-world instance from the point-estimation audit, draws one sample
of $N=1600$ pair distances at $\alpha=0.05$, and evaluates 4,331 Logistic
profiles only after that sample is fixed. The realized tail deviation is
$0.00962$, below the common DKW radius $0.03395$, and every exact profile index
lies in its simultaneously valid interval. Forty-nine profiles with no positive
sampled-mean lower bound correctly return the vacuous interval $[0,1]$.

\appendices

\section{Preliminary Inequalities and Notations}
\label{app:preliminaries}

\subsection{Cheeger's Inequality and Degree Ratio Conversion}
\label{app:cheeger}
Let $G=(V,E)$ be a finite connected graph satisfying
$1\le \delta\le d(v)\le \Delta$. The volume of a subset $S \subset V$ is defined as
$\mathrm{vol}(S):=\sum_{v\in S} d(v)$. The volume-based Cheeger constant is defined
by $\Phi:=\min_{S\subset V,\ 0<\mathrm{vol}(S)\le \mathrm{vol}(V)/2} \frac{|\partial S|}{\mathrm{vol}(S)}$.
The relationship between the spectral gap $\lambda_2$ of the normalized Laplacian
and $\Phi$ is provided by Cheeger's inequality:
\begin{equation}
\frac{\lambda_2}{2} \le \Phi \le \sqrt{2\lambda_2}.
\end{equation}
When node degrees are bounded, $\mathrm{vol}(S)$ and $|S|$ are mutually bounded by
$\delta |S|\le \mathrm{vol}(S)\le \Delta |S|$.

\subsection{Pointwise Bound for Logistic Weights}
\label{app:logistic_bound}
Let the weight function be defined as $w(r)=1/(1+e^{a(r-h_0)})$. Its derivative satisfies
\begin{equation}
\frac{dw}{dr} = -a \cdot w(r)(1-w(r)),
\end{equation}
and obeys the symmetric exponential bound
\begin{equation}
w(r)(1-w(r))=\frac{1}{2+2\cosh(a(r-h_0))} \le e^{-a|r-h_0|},
\end{equation}
which is derived directly from the inequality $\cosh x \ge e^{|x|}/2$.

\subsection{Pair-Ball Counting Identity}
\label{app:pair_ball_identity}
Let $B_r(u)$ denote the ball of radius $r$ centered at $u$ under graph distance.
The fraction of unordered pairs $\tau_r$ separated by a distance greater than $r$
satisfies
\begin{equation}
\tau_r = \frac{1}{M} \cdot \frac{1}{2}\sum_{u\in V} |V\setminus B_r(u)|.
\end{equation}
Reason: Each unordered pair $\{i,j\}$ satisfying $\mathrm{dist}(i,j)>r$ is counted
exactly twice in the right-hand summation: once for $u=i$ (where $j \in V\setminus B_r(i)$)
and once for $u=j$ (where $i \in V\setminus B_r(j)$).

\textbf{Measure-conversion remark:} The normalized Laplacian operator and Cheeger
volume growth are formulated in degree-weighted volume measure, whereas $\tau_r$ for
the uniform all-pairs prior is defined under pairwise counting measure. The measure
conversion $\delta|S|\leq\operatorname{vol}(S)\leq\Delta|S|$ necessarily introduces
the degree ratio $\beta=\Delta/\delta$ into the spectral certificate. No
bounded-degree-ratio assumption is required by
Theorems~\ref{thm:universal_transfer} and \ref{thm:sampled_certificate}. If $\beta$
grows across a heavy-tailed graph family, the spectral formulas remain valid
graph-by-graph, though size-uniform constants are not guaranteed.

\section{Verification of Proposition \ref{prop:spectral_nonidentifiability}}
\label{app:cospectral_counterexample}
Let the vertex set be $\{0,1,\ldots,6\}$. The two edge sets shown in
Fig.~\ref{fig:cospectral_distance_counterexample} are
\begin{align*}
E_A={}&\{01,12,13,14,25,26\},\\
E_B={}&\{03,04,13,14,23,24,45,56\},
\end{align*}
where $ij$ abbreviates the undirected edge $\{i,j\}$. Their sorted degree
sequences are $(1,1,1,1,1,3,4)$ and $(1,2,2,2,2,3,4)$, respectively, so both
have $\beta=4$.

For either graph, exact symbolic expansion of the random-walk Laplacian
$L_{\mathrm{rw}}=I-D^{-1}A$ gives
\begin{equation}
\det(xI-L_{\mathrm{rw}})
=\frac{x(x-2)(x-1)^3(2x^2-4x+1)}{2}.
\label{eq:cospectral_characteristic_polynomial}
\end{equation}
Because $L_{\mathrm{rw}}$ is similar to the normalized Laplacian
$\mathcal L=I-D^{-1/2}AD^{-1/2}$, factoring
\eqref{eq:cospectral_characteristic_polynomial} yields the common spectrum in
\eqref{eq:cospectral_common_spectrum}. Direct enumeration of the 21 unordered
pairs yields the two distance-count vectors in
\eqref{eq:cospectral_distance_histograms}. They differ, and their induced tails
cross at the radii stated in the proposition, completing the verification.

\section{Proof of the Spectral Tail Bound Lemma}
\label{app:proof_spectral_tail}

\begin{lemma}[Spectral Tail Bound]
\label{lem:spectral_tail_bound}
Let $q=\lambda_2/2$, and let $r_*$ be defined as in
\eqref{eq:activation_radius}. For every integer $r\geq0$,
\begin{equation}
\tau_r\leq
\begin{cases}
1,&r<r_*,\\
\min\{1,c_{n,\beta}(1-q)^{r-r_*}\},&r\geq r_*.
\end{cases}
\label{eq:explicit_integer_tail}
\end{equation}
The activation radius satisfies \eqref{eq:explicit_activation_radius}. For every
real $r\geq r_*$, the continuous relaxation is given by
\begin{equation}
\tau_r\leq
\bar c_{n,\beta}e^{-q(r-r_*)}.
\label{eq:explicit_real_tail}
\end{equation}
\end{lemma}
\begin{proof}
For a fixed source node $u$, let $B_t:=B_t(u)$ and define
$t_*(u)=\min\{t:\mathrm{vol}(B_t)>\mathrm{vol}(V)/2\}$.
When $\mathrm{vol}(B_t)\le \mathrm{vol}(V)/2$, Cheeger's inequality
(Appendix~\ref{app:cheeger}) yields $|\partial B_t|\ge \Phi \mathrm{vol}(B_t)$.
The volume growth satisfies
\begin{equation}
\mathrm{vol}(B_{t+1})-\mathrm{vol}(B_t)
=\mathrm{vol}(B_{t+1}\setminus B_t)
\geq|\partial B_t|
\geq\Phi\mathrm{vol}(B_t).
\end{equation}
The first inequality holds because all boundary edges are incident to the newly
reached distance layer, whose total degree is at least equal to the boundary-edge
count. Cheeger's inequality provides $\Phi\geq\lambda_2/2=q$. Starting from
$\mathrm{vol}(B_0)\geq\delta$ and applying $\mathrm{vol}(V)\leq n\Delta$ yields
\begin{equation}
t_*(u)\leq
1+\left\lfloor
\frac{\ln(n\beta/2)}{\ln(1+q)}
\right\rfloor,
\end{equation}
which establishes \eqref{eq:explicit_activation_radius}.

For $t\geq r_*$, the complement $S_t=V\setminus B_t$ contains at most half of the
total graph volume. Applying the boundary expansion argument to $S_t$ yields
$\mathrm{vol}(S_{t+1})\leq(1-q)\mathrm{vol}(S_t)$, from which it follows that
\begin{equation}
|V\setminus B_t(u)|
\leq\frac{n\beta}{2}(1-q)^{t-r_*}.
\end{equation}
Averaging across all source nodes $u$ via the pair-ball identity in
Appendix~\ref{app:pair_ball_identity} yields
\begin{equation}
\tau_t
\leq\frac{n\beta}{2(n-1)}(1-q)^{t-r_*}
=c_{n,\beta}(1-q)^{t-r_*},
\end{equation}
establishing \eqref{eq:explicit_integer_tail}. For real $r\geq r_*$, let $t=\lfloor r\rfloor$.
Because graph distances are integral, $\tau_r=\tau_t$, and
$(1-q)^{t-r_*}\leq e^q e^{-q(r-r_*)}\leq e\,e^{-q(r-r_*)}$, which proves
\eqref{eq:explicit_real_tail}.
\end{proof}

\begin{lemma}[Activation-Mass Lower Bound]
\label{lem:activation_mass}
Let $r_*=\max_u t_*(u)$ denote the radius constructed in
Lemma~\ref{lem:spectral_tail_bound}. Under the uniform distribution over
unordered node pairs,
\begin{equation}
\mathbb P_{\mathbf u}\{h(u,v)\leq r_*\}\geq\frac{1}{4\beta}.
\label{eq:close_pair_mass}
\end{equation}
Consequently, if $h_0\geq r_*$, then
\begin{equation}
A:=\mathbb E_{\mathbf u}[w(h)]=1-J\geq\frac{1}{8\beta}.
\label{eq:activation_floor}
\end{equation}
\end{lemma}
\begin{proof}
For every $u$, the definition of $r_*$ ensures
$\mathrm{vol}(B_{r_*}(u))>\mathrm{vol}(V)/2$, implying
$|B_{r_*}(u)|>n/(2\beta)$. If $n\geq4\beta$, then
$|B_{r_*}(u)|-1\geq n/(4\beta)$. Double-counting ordered endpoints yields
\[
\mathbb P_{\mathbf u}\{h(u,v)\leq r_*\}
=\frac{\sum_u(|B_{r_*}(u)|-1)}{n(n-1)}
\geq\frac{1}{4\beta}.
\]
If $n<4\beta$, graph connectivity and $r_*\geq1$ ensure that all graph edges are
counted, so the probability is at least
$|E|/M\geq2/n>1/(4\beta)$. Finally, $h\leq r_*\leq h_0$ implies
$w(h)\geq1/2$, which completes the proof of \eqref{eq:activation_floor}.
\end{proof}

\section{Proof of the Exponential Upper Bound on J}
\label{app:proof_J_bound}

\begin{theorem}[Exponential Upper Bound on J]
\label{thm:J_bound}
Let $H:=h_0-r_*\geq0$ and $q=\lambda_2/2$. Then
\begin{equation}
J\leq
e^{-aH}
+\bar c_{n,\beta}\Psi(a,q,H)
+\bar c_{n,\beta}\frac{a}{a+q}e^{-qH}.
\label{eq:explicit_J_bound}
\end{equation}
Consequently,
\begin{equation}
J\leq
(1+\bar c_{n,\beta})(1+aH)
e^{-\min\{a,q\}H}.
\label{eq:simplified_J_bound}
\end{equation}
\end{theorem}
\begin{proof}
By definition and Appendix~\ref{app:logistic_bound},
$J=\int_{-\infty}^{+\infty}\tau_r a w(r)(1-w(r))\,dr$. The integral is partitioned
into $(-\infty,r_*]$, $[r_*,h_0]$, and $[h_0,\infty)$.
Over the first interval, $\tau_r\leq1$, yielding
\begin{equation}
I_A\leq
\int_{-\infty}^{r_*}a e^{-a(h_0-r)}\,dr
=e^{-aH}.
\end{equation}
Over the second interval, applying \eqref{eq:explicit_real_tail} with $t=r-r_*$ yields
\begin{equation}
I_B
\leq\bar c_{n,\beta}a e^{-aH}
\int_0^H e^{(a-q)t}\,dt
=\bar c_{n,\beta}\Psi(a,q,H).
\end{equation}
Over the third interval, setting $t=r-h_0$ yields
\begin{equation}
I_C
\leq
\bar c_{n,\beta}a e^{-qH}
\int_0^\infty e^{-(a+q)t}\,dt
=
\bar c_{n,\beta}\frac{a}{a+q}e^{-qH}.
\end{equation}
Summation across all three intervals establishes \eqref{eq:explicit_J_bound}.
Finally, utilizing $\Psi(a,q,H)\leq aH e^{-\min\{a,q\}H}$ and bounding the remaining
exponentials by $e^{-\min\{a,q\}H}$ establishes \eqref{eq:simplified_J_bound}.
\end{proof}

\section{Proof of Theorem \ref{thm:spectral_bound}}
\label{app:proof_theorem1}
\begin{proof}
The one-moment relaxation \eqref{eq:universal_transfer_bound} establishes
$D_{\mathrm{KL}}(p\Vert u)\leq-\ln(1-J)$. Lemma~\ref{lem:activation_mass} provides
$1-J\geq c_\beta:=1/(8\beta)$ whenever $h_0\geq r_*$. Combining this activation
bound with Theorem~\ref{thm:J_bound} yields
\begin{equation}
D_{\mathrm{KL}}(p\Vert u)
\leq
-\ln\!\left(
1-\min\left\{\mathcal J(a,q,H),1-c_\beta\right\}
\right).
\end{equation}
For $0\leq x\leq1-c_\beta$, the convexity of $-\ln(1-x)$ and the secant segment
joining $0$ and $1-c_\beta$ provide
\begin{equation}
-\ln(1-x)
\leq
\frac{\ln(1/c_\beta)}{1-c_\beta}x
=g_\beta x.
\label{eq:KL_secant_uniform}
\end{equation}
Substituting \eqref{eq:explicit_J_bound} establishes
\eqref{eq:finite_spectral_upper_bound} and
\eqref{eq:linearized_spectral_upper_bound}. Substituting
\eqref{eq:simplified_J_bound} and $C_I=g_\beta(1+\bar c_{n,\beta})$ yields
\eqref{eq:spectral_upper_bound}. Since
\begin{equation}
I=\frac{D_{\mathrm{KL}}(p\Vert u)}{\ln M},
\end{equation}
division by $\ln M$ completes the proof.
\end{proof}

\section{Proof of Corollary \ref{cor:prior_extension} (Demand-Prior Extension)}
\label{app:proof_prior_extension}
\begin{proof}
Let $\tau_r^{(\pi)}=\sum_{k\in\Omega:h_k>r}\pi_k$ and
$J_\pi=\mathbb E_\pi[1-w(h)]$. Equation~\eqref{eq:universal_transfer_bound} yields
\begin{equation}
D_{\mathrm{KL}}(\mathbf p^{(\pi)}\Vert\boldsymbol{\pi})
\leq-\ln(1-J_\pi).
\label{eq:prior_J_KL}
\end{equation}
Because $\Omega\subseteq K$ and $\pi_k\leq\max_{\ell\in\Omega}\pi_\ell$, it follows that
\[
\tau_r^{(\pi)}
\leq M\max_{\ell\in\Omega}\pi_\ell\,\tau_r
=\kappa_\pi\tau_r,
\qquad
J_\pi\leq\kappa_\pi J.
\]
Furthermore, $h_k\leq r_*\leq h_0$ implies $w_k\geq1/2$, yielding
$1-J_\pi=A_\pi\geq\eta_\pi/2$. Consequently,
\begin{equation}
-\ln(1-J_\pi)
\leq
\frac{\ln(2/\eta_\pi)}{1-\eta_\pi/2}J_\pi
\leq g_\pi\kappa_\pi J,
\end{equation}
where the first inequality follows from the secant bound on $0\leq J_\pi\leq1-\eta_\pi/2$.
Substituting Theorem~\ref{thm:J_bound} and dividing by $\ln(1/\pi_{\min})$ completes
the proof.
\end{proof}

\section{Proof of Corollary \ref{cor:finite_radius_evaluation}}
\label{app:proof_finite_radius}
\begin{proof}
The endpoint-prior tail satisfies
\[
\mathbb P_\pi\{D_G>r\}
\leq\kappa_\pi\mathbb P_{\mathbf u}\{D_G>r\}
\leq\overline\tau_{r,\pi}.
\]
Because $w(r)$ is non-increasing, summation by parts over the integral distance
distribution, together with $D_G\leq\operatorname{diam}(G)\leq\overline R_G$,
yields
\[
A_\pi
=w(\overline R_G)+
\sum_{r=1}^{\overline R_G-1}
[w(r)-w(r+1)]\mathbb P_\pi\{D_G\leq r\}.
\]
Each coefficient in the sum is nonnegative, so substituting
$\mathbb P_\pi\{D_G\leq r\}\geq1-\overline\tau_{r,\pi}$ establishes
\eqref{eq:finite_radius_response_floor}. Furthermore, \eqref{eq:prior_J_KL} yields
$D_{\mathrm{KL}}(\mathbf p^{(\pi)}\Vert\boldsymbol{\pi})\leq-\ln A_\pi\leq-\ln L_\pi$,
establishing the nontrivial term in \eqref{eq:finite_radius_imbalance}.

For the range-aware term, the convexity of $x\ln x$ on $[m,1]$ places it below the
secant line joining $(m,m\ln m)$ and $(1,0)$. Setting $\mu=A_\pi$ and
$\nu=\mathbb E_\pi[w(D_G)\ln w(D_G)]$ yields $\nu\leq-t_m(1-\mu)$. Direct
substitution into $D_{\mathrm{KL}}=\nu/\mu-\ln\mu$ produces
\[
D_{\mathrm{KL}}\leq
g_m(\mu):=t_m-\frac{t_m}{\mu}-\ln\mu .
\]
Because $g_m'(\mu)=(t_m-\mu)/\mu^2$, its maximum over $\mu\in[L_\pi,1]$ is given
precisely by \eqref{eq:range_aware_function}, establishing
\eqref{eq:finite_radius_range_aware}.
When $m=1$, every response is unity and the divergence vanishes. The uniform
specialization is recovered by setting $\pi_k=1/M$.
\end{proof}

\section{Proof of Proposition \ref{prop:data_driven_cert} (Data-Driven Certificate)}
\label{app:proof_prop3}
\begin{proof}
Let $w_\rho=w(\rho)$. Starting from
$J=\int_{-\infty}^{+\infty}\tau_\rho a w_\rho(1-w_\rho)\,d\rho$, the integral is
partitioned at $r$.

\textbf{Interval $(\boldsymbol{-\infty, r]}$:} Here, $\tau_\rho \le 1$, yielding
\begin{equation}
\int_{-\infty}^{r}\tau_\rho a w_\rho(1-w_\rho)\,d\rho
\leq \int_{-\infty}^{r}a e^{-a(h_0-\rho)}\,d\rho
= e^{-a(h_0-r)}.
\end{equation}

\textbf{Interval $[\boldsymbol{r, \infty)}$:} Here, $\tau_\rho \le \tau_r$ (since $\tau$ is non-increasing), yielding
\begin{equation}
\int_{r}^{+\infty}\tau_\rho a w_\rho(1-w_\rho)\,d\rho
\leq \tau_r\int_{r}^{+\infty}a w_\rho(1-w_\rho)\,d\rho
\leq \tau_r.
\end{equation}
Summing both intervals yields $J\leq B_r:=\tau_r+e^{-a(h_0-r)}$. If $B_r<1$,
Equation~\eqref{eq:universal_transfer_bound} establishes
\[
I\leq \frac{-\ln(1-B_r)}{\ln M}.
\]
When $B_r\leq1/2$, this simplifies to $I\leq2B_r/\ln M$. If $B_r\geq1$, this
particular certificate becomes vacuous.
\end{proof}

\section{Proof of Theorem \ref{thm:sampled_certificate}}
\label{app:proof_sampled_certificate}
\begin{proof}
Let
\[
\widehat\tau_N(r)=
\frac{1}{N}\sum_{\ell=1}^{N}\mathbf 1\{H_\ell>r\}
\]
denote the empirical distance tail. The Dvoretzky--Kiefer--Wolfowitz--Massart
inequality invoked in the main manuscript provides
\[
\Pr\!\left\{
\sup_{r\in\mathbb R}
|\widehat\tau_N(r)-\tau_r^{(\pi)}|
>\epsilon
\right\}
\leq 2e^{-2N\epsilon^2}.
\]
Setting $\epsilon=\epsilon_{N,\alpha}$ evaluates the right-hand side to $\alpha$.
This event depends only on the sampled and population distance tails and is
therefore common to every $w\in\mathcal W$. On the complementary event,
Theorem~\ref{thm:universal_transfer} and
$\int_{-\infty}^{\infty}[-w'(r)]\,dr=1$ yield, simultaneously for every such
$w$,
\begin{align*}
|J_{\pi,w}-\widehat J_{N,w}|
&=
\left|
\int_{-\infty}^{\infty}
[\tau_r^{(\pi)}-\widehat\tau_N(r)][-w'(r)]\,dr
\right|\\
&\leq
\sup_r|\tau_r^{(\pi)}-\widehat\tau_N(r)|
\leq\epsilon_{N,\alpha},
\end{align*}
where Tonelli's theorem gives
\[
\widehat J_{N,w}
=\int\widehat\tau_N(r)[-w'(r)]\,dr
=\frac{1}{N}\sum_{\ell=1}^{N}[1-w(H_\ell)].
\]
Writing $\phi_w(r)=w(r)\ln w(r)$, the same event and
$\int|\phi_w'(r)|\,dr=2/e$ give
\begin{align*}
|\nu_{\pi,w}-\widehat\nu_{N,w}|
&=
\left|
\int_{-\infty}^{\infty}
[\tau_r^{(\pi)}-\widehat\tau_N(r)]\phi_w'(r)\,dr
\right|\\
&\leq \frac{2}{e}\epsilon_{N,\alpha},
\end{align*}
where the empirical-tail identity follows by applying the signed integration
formula to each sampled distance. Since the two total-variation constants are
the same for every admissible profile, both inequalities hold over the entire
class without a union bound.

Because $A_{\pi,w}=1-J_{\pi,w}$ and
$\widehat A_{N,w}=1-\widehat J_{N,w}$,
\eqref{eq:sampled_profile_uniform_moments} is established. Clipping
$\widehat J_{N,w}+\epsilon_{N,\alpha}$ at unity gives
\eqref{eq:sampled_J_bound}. When the clipped bound remains strictly below unity,
substitution into
\eqref{eq:universal_transfer_bound} proves \eqref{eq:sampled_I_certificate}. Finally,
$A_{\pi,w}\leq\widehat A_{N,w}+\epsilon_{N,\alpha}$ combined with
The calibrated-envelope rule \eqref{eq:operational_ceiling} establishes
\eqref{eq:sampled_operational_rejection}.
\end{proof}

\begin{proof}[Proof of Corollary \ref{cor:sampled_moment_certificate}]
Let $\mu=A_\pi$ and $\nu=\mathbb E_\pi[w(H)\ln w(H)]$. Because
$w(H)\in[0,1]$ and $w(H)\ln w(H)\in[-1/e,0]$, Hoeffding's inequality
\cite{hoeffding1963probability} and a union bound establish, with probability at
least $1-\alpha$,
\[
\mu\in[\mu_L,\mu_U],
\qquad
\nu\in[\nu_L,\nu_U] .
\]
The function $f_\nu(\mu)$ is monotonically increasing in $\nu$. For a fixed $\nu$,
its unique stationary point occurs at $\mu=-\nu$, where it is maximized;
consequently, its minimum over a closed positive interval is attained at an endpoint,
and its maximum is attained at an endpoint or at $-\nu$. Applying these properties
to the confidence rectangle, followed by the exact identity
\eqref{eq:direct_KL_reduction} and normalization, proves
\eqref{eq:sampled_moment_certificate}. When $\mu_L=0$, no finite logarithmic
upper bound is yielded by this rectangle, returning the normalized range $[0,1]$.
\end{proof}

\section{Proof of Proposition \ref{prop:sampling_consistency} (Sampling Consistency)}
\label{app:proof_prop4}
\begin{proof}
Let $W=w(h)$ for a uniformly sampled pair, and let
\begin{equation}
\mu=\mathbb E[W],
\qquad
\nu=\mathbb E[W\ln W].
\end{equation}
Direct substitution of $p_k=w_k/(M\mu)$ yields the exact scalar-moment identity
\eqref{eq:moment_identity} stated in the supporting result above.
For samples $W_1,\ldots,W_N$, let $\widehat\mu_N=N^{-1}\sum_{\ell=1}^N W_\ell$ and
$\widehat\nu_N=N^{-1}\sum_{\ell=1}^N W_\ell\ln W_\ell$ be defined, and substitute
these sample moments into \eqref{eq:moment_identity} to obtain $\widehat I_N$.

On a fixed connected graph, $W\in[w_{\min},1]$ for some $w_{\min}>0$, while
$W\ln W\in[-1/e,0]$. Hoeffding's inequality therefore establishes
$|\widehat\mu_N-\mu|=O_{\mathbb P}(N^{-1/2})$ and
$|\widehat\nu_N-\nu|=O_{\mathbb P}(N^{-1/2})$.
The mapping $(\mu,\nu)\mapsto(\nu/\mu-\ln\mu)/\ln M$ exhibits bounded derivatives
within a neighborhood of the fixed $\mu>0$, and the mean-value theorem establishes
the stated convergence rate. For a growing graph family, a uniform convergence rate
additionally requires a uniform lower bound on $\mu$; smoothing alone does not
supply such a population bound.
\end{proof}

\clearpage
\bibliographystyle{IEEEtran}
\bibliography{IEEEabrv, reference-v3}

\end{document}